\documentclass[preprint,12pt,authoryear]{elsarticle}
\usepackage[T1]{fontenc}
\usepackage[utf8]{inputenc}
\usepackage{lmodern}
\usepackage[letterpaper,margin=1in]{geometry}
\usepackage{amsmath,amssymb,amsthm}
\usepackage{graphicx,booktabs,array}
\usepackage[font=small,labelfont=bf,labelsep=period,justification=raggedright,singlelinecheck=false]{caption}
\usepackage{microtype,xcolor}
\usepackage[hidelinks]{hyperref}
\usepackage{lineno}\linenumbers        % remove the % at the start of this line for line numbers

\newtheorem{theorem}{Theorem}
\newtheorem{proposition}{Proposition}
\newtheorem{corollary}{Corollary}

\DeclareMathOperator{\tr}{tr}            % trace
\DeclareMathOperator{\sym}{sym}          % symmetric part of a matrix
\DeclareMathOperator{\diag}{diag}
\newcommand{\E}{\mathbb{E}}              % expectation
\newcommand{\one}{\mathbf{1}}            % vector of ones
\newcommand{\norm}[1]{\lVert #1\rVert}
\newcommand{\ip}[2]{\langle #1,#2\rangle}

\journal{Transportation Research Part B}
\usepackage{wangpreprint}
\begin{document}

\begin{frontmatter}

\title{Can location data explain logistics clusters? Spatial feedback, correlated shocks and graph neural networks}
% Other titles considered:
% \title{Why do logistics clusters form? What spatial Durbin models and graph neural networks can identify}
% \title{Can warehouse location data identify spatial feedback?}

% The manuscript is anonymous. Author details are in titlepage.tex.
\author{Kailai Wang}
\ead{kwang43@central.uh.edu}

\address{Department of Industrial and Systems Engineering,
Cullen College of Engineering, University of Houston,
Houston, TX 77204, USA}

\begin{abstract}
Warehouses cluster because firms benefit from each other (feedback) or because neighboring zones share advantages that the data do not record.
Only feedback implies that a subsidized warehouse brings others to nearby zones.
This paper examines when a spatial Durbin model (SDM) or a graph neural network can distinguish the two.
On a single graph, exchanging the coefficients of feedback and correlated shocks leaves the distribution of outcomes unchanged once the covariate function absorbs a spillover term, and no third model fits if zone-level shocks are uncorrelated.
A limit on how far covariates act can identify feedback, as can persistent and yearly shocks that spread differently if feedback acts within the year.
The error of the most powerful test between the two mechanisms can be computed for any panel, and the evidence shrinks with every step over which a network passes covariates.
Under weak dependence, separate graphs add little, because they can be exchanged with the coefficients.
The results are not specific to warehouses.
In panels of 623 ZIP Code Tabulation Areas in Texas, US, a static SDM for Dallas--Fort Worth implies 0.17 additional warehouses elsewhere per subsidized warehouse, other sectors held fixed.
A model with correlated shocks implies none and fits equally well.
If the fitted SDM were true, even the most powerful test would confuse the two in about 40\% of such panels.
Sector associations are nearly the same under both mechanisms, so forecasts that take observed activity as given are safer than forecasts of induced development.
\end{abstract}


\end{frontmatter}

\section{Introduction}
\label{sec:intro}

How much of the development around a new logistics park can a planning agency credit to the park? One operator may open a warehouse nearby to share carriers with the park's tenants. Another would have chosen the same interchange even if the park had never been built. In the first case, the park brings further development to its surroundings. In the second, it changes only its own site, and the region would do better to extend highway access and serviced land. Spatial panel models summarize the first possibility in a feedback coefficient.
The spatial Durbin model \citep[SDM;][]{anselin1988spatial,lesage2009introduction} relates the number of warehouses in a zone to the average number in adjacent zones and to the covariates of both.
If feedback is positive, a subsidy that brings a warehouse to one zone also adds warehouses in the rest of the region.
The spatial Durbin error model \citep[SDEM;][]{lesage2009introduction} describes the second possibility.
It keeps the covariates, replaces feedback by shocks that are correlated between neighbors, and implies that no additional warehouses appear elsewhere.
Fitted to the published panel for Dallas--Fort Worth \citep{wang2025examining}, the two models predict almost the same warehouse counts and fit equally well, although only the first implies that a subsidized warehouse brings others.

The disagreement matters for some uses but not for others.
In freight generation modeling, the inputs for a zone are the number of establishments and their employment \citep{holguinveras2017using}.
To forecast the number of warehouses after a change in wholesale trade or trucking, one needs the response to observed covariates, and here the two models agree.
To appraise a measure that acts on a single site, such as a tax abatement or a zoning permit, one needs the response to a change in the return at that site, and here they can differ completely. The same project can then pass an appraisal under one model and fail it under the other.

Flexible models of location make the question harder to answer.
Boosted trees find thresholds in the response of warehousing to other sectors, but they contain no feedback \citep{wang2023integrating}.
Graph neural networks (GNNs) have recently been applied to residential location choice \citep{cheng2026graph}, and with a spatial lag \citep{villarraga2025designing,zhang2026scalable} they can combine such thresholds with feedback.
Such a network learns how covariates act, possibly over several steps of the graph.
What the feedback coefficient then measures is not obvious, because a function that draws on distant covariates can imitate the spillovers that feedback creates.

This paper asks whether location data can distinguish feedback from correlated shocks, and how the answer depends on the way covariates are modeled.
The question is not specific to warehouses, since it arises wherever a spatial lag of an outcome or of a latent propensity is read as interaction (Section~\ref{sec:literature}).
The paper makes three contributions.
First, it shows when the two mechanisms are observationally equivalent and when feedback is identified.
When both spread along the same graph, swapping their coefficients and adjusting the effects of covariates gives a second model that fits any data equally well (Theorem~\ref{thm:exchange}).
The exchange follows from the reduced form of the model, and special cases were known: for models without covariates \citep{lee2010efficient}, for linear spatial lag models \citep{cook2020model}, and as the common-factor relation between the spatial error model and the SDM \citep{burridge1981testing}.
What the paper adds is that the exchange holds for any covariate function, including a graph network, and that no third model fits when the shocks specific to each zone are uncorrelated.
The data therefore reveal the two coefficients, but not which of them is feedback.
The answer can come from an assumption about the covariates, such as the number of steps over which a GNN passes them along the graph.
An analyst who sets this number by predictive performance also decides, perhaps without noticing, what counts as feedback.
The answer can also come from the shocks.
If lasting advantages, such as land supply, spread across zones differently from the shocks of a single year, feedback that acts within the year can be identified without any assumption about how covariates act (Proposition~\ref{prop:shocks}).
This route takes many zones, however, because a panel of any length shows a lasting advantage only once for each zone, and it does not detect feedback that builds up over several years.
Second, the paper measures how much a given panel can reveal.
Even the most powerful test sometimes picks the wrong mechanism, and a single regression shows how often (Theorem~\ref{thm:evidence}).
This error also limits how precisely anyone can estimate the development that a subsidized site brings to other zones.
If a network passes all covariates further along the graph, the number of zones needed to distinguish the mechanisms rises at least exponentially with the number of steps (Proposition~\ref{prop:depth}).
In simulations, however, flexible functions of nearby covariates help, because they remove the false feedback that a linear model reports when the true relationship is curved.
Third, the paper examines a natural remedy, which is to give each mechanism its own graph.
Firms may respond to each other along truck routes, while shocks to the land market cross the nearest zone border.
A model with both mechanisms is also hard to estimate on a single graph \citep{dubin2004spatial}.
But the mechanisms can exchange their graphs as well, and as long as dependence is weak the data then look almost the same (Theorem~\ref{thm:twographs}).
The data show how strong the dependence along each graph is, but in that case they say little about whether it is feedback or correlated shocks.
A second graph then identifies feedback only if the analyst already knows that shocks do not travel along the feedback graph.

An application to three metropolitan areas in Texas, US (Houston, Austin and Dallas--Fort Worth), shows that the problem is not only theoretical. 
Once correlated shocks are allowed along the same graph, none of the three areas shows clear evidence of feedback.
Houston and Austin show little spatial dependence of either kind, so Dallas--Fort Worth is the informative case, and the application as a whole concerns weak dependence.
With separate graphs, the answer for Dallas--Fort Worth depends on which mechanism is assumed to follow shared borders.
Feedback appears in one case and disappears in the other, although the two versions fit equally well.
The associations between warehousing and other sectors, by contrast, are nearly the same under both mechanisms, and so are the thresholds that the networks suggest.

The rest of this paper is structured as follows.
Section~\ref{sec:literature} reviews earlier work, and Section~\ref{sec:model} describes the two mechanisms in a model of warehouse entry.
Section~\ref{sec:ident} presents the identification results and the estimation method, with proofs in \ref{app:proofs}.
After a check on simulated panels in Section~\ref{sec:simulation}, Section~\ref{sec:texas} applies them to the Texas data.
Section~\ref{sec:discussion} discusses what the results mean for project appraisal, how large a local intervention would have to be to separate the two mechanisms, and the limits of the analysis.

\section{Literature Review}
\label{sec:literature}

\subsection{Spatial dependence in freight and travel demand models}

Evidence on logistics clusters is hard to interpret.
In the survey of \citet{vandenheuvel2014proximity}, co-located logistics firms more often pool transportation capacity, which is a benefit of having neighbors.
They also report better road access, which points to an advantage of the place, although the authors leave open whether good roads attracted the firms or were built for them.
Across US counties, logistics activity has concentrated in clusters \citep{rivera2014logistics}.
Within metropolitan areas, warehouses have often moved toward the urban fringe \citep{dablanc2014logistics,kang2020relative,sakai2015locational}.
Between 2005 and 2020, their concentration across counties fell in Houston and, to a lesser degree, in Austin, and it hardly changed in Dallas--Fort Worth \citep{cidell2025changing}.
The same study notes that nearly all Amazon warehouses in Austin lie on the side facing San Antonio, a second large market.
Warehouses drawn to the same market end up close together even if they do not respond to each other, so a map leaves both readings open.
Location models point to land, accessibility and demand \citep{sakai2020location}.
A recent count model for Spanish municipalities reaches similar conclusions and leaves the dependence between municipalities to future work with spatial lag or spatial error models \citep{mendezortega2026beyond}.

Freight and travel demand models have long allowed for spatial dependence \citep[e.g.,][]{novak2011nationwide}, but not always in the same part of the model.
Many use a spatial lag, in which the outcomes or propensities of neighbors enter directly, for instance in models of firm location \citep{lambert2010two}, firm relocation \citep{zhou2016discrete}, freight trips to retailers \citep{sanchezdiaz2016exploratory}, and crash and injury counts \citep{castro2012latent,narayanamoorthy2013accommodating}.
Others place the dependence in factors that the data do not record.
\citet{garrido2000forecasting} let the errors of a probit model of freight shipments be correlated over space and time, and recent models of mode choice \citep{villarraga2025hierarchical} and bicycle counts \citep{yadav2026scalable} use latent spatial terms.
The choice is often argued on general grounds.
\citet{narayanamoorthy2013accommodating} prefer the lag because it lets the covariates of neighbors matter as well.
\citet{hwang2027spatial} reject it, in part because people do not observe the latent propensities of others, and combine the covariates of neighbors with correlated errors, as in the SDEM.
Fit does not always help either: for freight delivered to retailers, a spatial lag and spatial errors can fit almost equally well \citep{reda2023modelling}.
Reading the lag as interaction takes a further assumption, such as the independence of unobserved factors across firms on which the peer effect in \citet{zhou2016discrete} rests.
This paper asks how far the data themselves can decide.

The United States publishes extensive data on freight flows, but most are too coarse to show clusters within a metropolitan area.
The Freight Analysis Framework, for example, treats each of the three areas studied here as a single zone \citep{bts2021freight}.
Counts of establishments by ZIP code and industry are finer and show where warehouses are within each area \citep{census2024county}.
With such counts for Texas, \citet{wang2023integrating} explain the number of warehouses with boosted trees, and \citet{wang2025examining} estimate spatial panels in which seven other sectors enter together with their spatial lags.
The latter study prefers the SDM to models with a spatial lag alone or with lag and error terms.
It does not consider the SDEM, which is the closest rival of the SDM because it contains the same covariates.

\subsection{What spatial data can identify}

Whether people influence each other or merely share the same conditions is an old question in travel demand modeling.
Colleagues who cycle to work may copy one another, or they may share a safe route that the data do not record.
\citet{walker2011correcting} find that the influence of peers on mode choice is overstated when such common factors are ignored, and \citet{maness2016indirect} correct for them in a model of bicycle ownership.
In econometrics the question is known as the reflection problem \citep{manski1993identification}. \citet{shalizi2011homophily} show that influence and unobserved similarity are generally confounded in observational network data.
Networks offer a way out, because the covariates of neighbors' neighbors affect a unit only through its neighbors \citep{bramoulle2009identification}.
The argument needs unobserved factors that are uncorrelated between neighbors or correlated in a known way \citep{bramoulle2020peer,peredafernandez2025identification}, and in spatial work it is hard to justify why distant covariates should have no direct effect \citep{gibbons2012mostly}.

Urban economics knows the same difficulty as the choice between agglomeration economies and natural advantage.
In the model of \citet{ellison1997geographic}, spillovers between plants and natural advantages of places have the same effect on the geographic concentration of an industry, so that concentration by itself is no evidence of spillovers.
Later studies therefore look for changes that reach one place and not its rivals, for instance by comparing counties that won a large plant with the runners-up \citep{greenstone2010identifying}, and Section~\ref{sec:program} returns to such designs.

The choice between the SDM and the SDEM raises the same issue, and applied work often leaves such choices to the data \citep{debarsy2025identification}.
\citet{burridge2016group} apply the Bayesian comparison of \citet{lesage2014what} and favor the SDEM, although both models imply similar spillovers.
Classical tests help less.
The common-factor test \citep{mur2006spatial} does not consider the SDEM, and robust Lagrange multiplier tests \citep{anselin1996simple} lose power once the covariates of neighbors are included \citep{millo2025empirical}.
A common recommendation is to start from the SDM, because ignoring correlated errors costs only efficiency, whereas leaving out a spatial lag of the outcome or the covariates causes bias \citep{lesage2009introduction,elhorst2010applied}.
This advice does not protect the feedback coefficient, because the SDM assumes that shocks are independent and therefore counts correlated shocks as feedback.
In simulations by \citet{cook2020model}, it reports feedback in every sample although neighbors only share unobserved factors.

Some limits of these models are known.
Without covariates, two filters with the same weight matrix cannot be distinguished \citep{lee2010efficient}.
With linear covariates, a spatial error model is an SDM whose coefficients satisfy a common-factor restriction \citep{burridge1981testing}, a spatial lag model can be rewritten as an SDEM with further lags of the covariates \citep{cook2020model}, and \citet{martellosio2020non} characterizes the networks and regressors for which a lag is not identified.
In the other direction, \citet{lee2016identification} show that the parameters of spatial Durbin panel models are generally identified.
That result is for the Durbin specification with linear covariates, and the question here is what remains of it when the covariate function is free and shocks may be correlated along the same graph.
Different matrices for the lag and the errors are no easy remedy, since several often look equally plausible \citep{gupta2026recent}.
These results take the regressors as given.
This paper lets the covariate function vary.
It shows when feedback and correlated shocks are observationally equivalent, with one graph or with two, that no further equivalent model exists on one graph, and how much evidence remains when the function is restricted.

\subsection{Flexible models with interpretable parameters}

Recent work in transportation combines neural networks with parameters that keep their meaning.
A network may supply part of the utility \citep{sifringer2020enhancing} or the taste parameters \citep{han2022neural}, or it may be restricted so that the utility of an alternative depends only on its own attributes \citep{wang2020deep}.
Good predictions do not show that such parameters are right.
In the simulations of \citet{kim2024new}, an unconstrained network predicts best but recovers willingness to pay less accurately than a linear model.
In a benchmark of 105 models, the data, the inputs and the choice set explain predictive performance better than the type of model \citep{wang2024comparing}.

Graph networks add dependence between alternatives or individuals.
They gather covariates along edges, one step per layer \citep{kipf2017semi,gilmer2017neural,hamilton2017inductive}, propagate the output of a feature network \citep{gasteiger2019predict}, or drop the nonlinearities between layers, which leaves a fixed linear propagation of the inputs \citep{wu2019simplifying}.
\citet{cheng2026graph} show that networks for residential location contain nested and spatially correlated logit models as special cases.
A spatial lag can be written in this form as well.
\citet{villarraga2025designing} recover one from a network for discrete choice, and \citet{zhang2026scalable} build a network that is equivalent to the linear spatial autoregressive model.
Others place the dependence in the errors, by adding correlated residuals to a graph network \citep{jia2020residual} or a spatial covariance to a neural network \citep{zhan2025neural}.
These studies decide in advance whether the dependence works through outcomes or through errors.

How covariates enter also matters for the lag.
A misspecified functional form can pass for spatial autocorrelation \citep{mcmillen2003spatial}.
In a model of freight generation, the coefficient of the lag falls by more than half once nonlinear functions of the covariates are allowed \citep{krisztin2018semi}.
Such functions have been estimated semiparametrically \citep{robinson2010efficient,su2010profile}, with splines for the SDM as well as the SDEM \citep{minguez2024pspatreg}, and with neural networks, where the lag keeps its coefficient \citep{wang2018partially} or becomes one more input \citep{xiao2023nonparametric}.
A function that is too flexible can absorb part of the lag, as \citet{geniaux2026flexible} shows for functions of location.

What a graph network does to the evidence about feedback has, to the author's knowledge, not been studied.
\citet{du2025peer} estimate feedback with neural networks and use the covariates of second-order neighbors as instruments, which assumes that these have no direct effect.
A graph network with two or more layers gives up this assumption, because these covariates then enter directly.
\citet{leung2025graph} justify shallow networks, but by interference that fades with distance.
This paper measures how much evidence is left after each layer, and shows when a network with correlated errors can take the place of feedback altogether.

\section{Warehouse entry and spatial dependence}
\label{sec:model}

\subsection{A location decision}
\label{sec:entry}

A simple model of warehouse entry shows where feedback and correlated shocks come from.
Let $Y_i$ be the number of warehouses in zone $i$.
The weight matrix $W$ links adjacent zones and has rows that sum to one, so $(WY)_i$ is the average number of warehouses in the zones next to zone $i$.
The profit of one more warehouse in zone $i$ is
\begin{equation}
\label{eq:profit}
\pi_i=a_i+\eta\,(WY)_i-\psi\,Y_i+s_i,\qquad \psi>0 .
\end{equation}
The term $a_i$ collects the recorded advantages of the location, such as access to highways and terminals and the trucking firms, plants and wholesalers in and around the zone, and $s_i$ collects those that the data do not record.
The coefficient $\eta$ measures the benefit of warehouses next door, which comes from shared carriers, backhauls and a common labor pool.
Each warehouse also raises land prices and truck traffic in its own zone, which lowers the profit of the next one, and $\psi$ measures the size of this effect.
Entry continues until a further warehouse would no longer pay \citep{bresnahan1991entry}.
With counts treated as continuous, profit is then zero in every zone, and dividing by $\psi$ gives, in vector form,
\begin{equation}
\label{eq:entry}
Y=\rho\,WY+g+S,\qquad \rho=\eta/\psi,\quad g=a/\psi,\quad S=s/\psi .
\end{equation}
The coefficient $\rho$, called feedback, is the benefit of warehouses next door divided by the cost of more warehouses in the same zone.
The word refers to this coefficient and not, as in \citet{lesage2009introduction}, to the part of a direct effect that returns to a zone through its neighbors.
Because \eqref{eq:entry} describes zones in which entry has run its course, it assumes that warehouses respond to their neighbors within the period of observation, and Section~\ref{sec:reach} takes up what follows if they respond more slowly.
The vectors $g$ and $S$ are the recorded and unrecorded advantages, now measured in warehouses.
If $g$ is linear in the covariates of a zone and its neighbors and $S$ is independent across zones, \eqref{eq:entry} is the SDM.

Unrecorded advantages need not be independent across zones.
An industrial park or an interchange often serves several zones, and zones in the same city share its land-use rules.
To allow for this, let $S=\lambda\,WS+U$, or $S=(I-\lambda W)^{-1}U$, where $I$ is the identity matrix, $\lambda$ is the strength of these correlated shocks and $U$ is the part specific to each zone.
Neighboring zones then develop together even if $\eta=0$ and no firm cares about its neighbors, as in the SDEM.
\citet{jia2008what} models discount stores that benefit from nearby stores of the same chain, and notes that correlated shocks could explain their clustering as well.

Many zones have no warehouse.
Even the first one would not pay there, so \eqref{eq:entry}, which rests on zero profit, does not hold.
What this means depends on what firms look at next door.
If they look at the demand for warehouse space, even where nothing has been built, \eqref{eq:entry} still describes this demand, and the count is zero wherever demand is too low for a first warehouse.
Section~\ref{sec:ident} shows that the two mechanisms are observationally equivalent, and this remains true here (Section~\ref{sec:evidence}).
If firms look only at warehouses that exist, a zone without any passes no feedback on to its neighbors, while shared advantages still connect it with them.
The zeros then help to distinguish the two mechanisms, and Section~\ref{sec:zeros} examines how much.

\subsection{Panel specification}
\label{sec:panel}

The data cover $N$ zones in $T$ years, and from here on $Y$ is the $N\times T$ matrix of warehouse counts.
The covariates in $X$ are the numbers of establishments in other sectors, which vary over time.
Those in $Z$ are fixed attributes of the zones, such as distances to highways and terminals.
The weight matrix $W$ is the adjacency matrix of a connected undirected graph with nonnegative weights and zero diagonal, with each row divided by its sum.
Write the recorded advantages as a function $g(X,Z)$ and insert $S=(I-\lambda W)^{-1}U$.
Conditional on $X$, $Z$ and the graph, \eqref{eq:entry} then becomes
\begin{equation}
\label{eq:general}
(I-\rho W)\,Y=g(X,Z)+(I-\lambda W)^{-1}U,\qquad \E(U\mid X,Z)=0,\qquad |\rho|<1,\ |\lambda|<1 .
\end{equation}
The shocks in $U$ have mean zero given the covariates, and the bounds on $\rho$ and $\lambda$ ensure that \eqref{eq:general} has exactly one solution for $Y$.
The covariate function $g$ may use the graph, so its value for one zone can depend on covariates of other zones.
With the linear function $g=\alpha+X\beta+WX\theta+Z\gamma$, the model is the SDM if $\lambda=0$, the SDEM if $\rho=0$, and the SLX model if both are zero \citep{halleckvega2015slx}.

The shocks have two parts, $U=\mu\one_T^\top+\varepsilon$, where $\one_T$ is a vector of $T$ ones.
The vector $\mu$ contains zone effects that do not change over time, and $\varepsilon$ contains the shocks of single years.
As in \citet{wang2025examining}, the zone effects are random effects and are assumed to be unrelated to the covariates.
\ref{app:tables} reports results with fixed effects.
The error filter $(I-\lambda W)^{-1}$ acts on both parts, as in \citet{kapoor2007panel}, and Section~\ref{sec:both} gives each part its own coefficient, as in \citet{baltagi2013generalized}.
Shocks that are common to all zones in a year can be absorbed by year effects in $g$.

For any $r$ between $-1$ and $1$, let $A_r=I-rW$ and $R_r=A_r^{-1}=\sum_{h\ge0}r^hW^h$.
The expected counts and their averages over neighbors are
\begin{equation}
\label{eq:mean}
m=\E(Y\mid X,Z)=R_\rho\,g,\qquad q=Wm .
\end{equation}
Since $m=g+\rho\,q$, the term $\rho\,q$ is what feedback adds to the expected counts.
The matrix $q$ is called the spillover field.

\subsection{Two responses to a change in local conditions}
\label{sec:response}

\begin{figure}[!htbp]
\centering
\includegraphics[width=\linewidth]{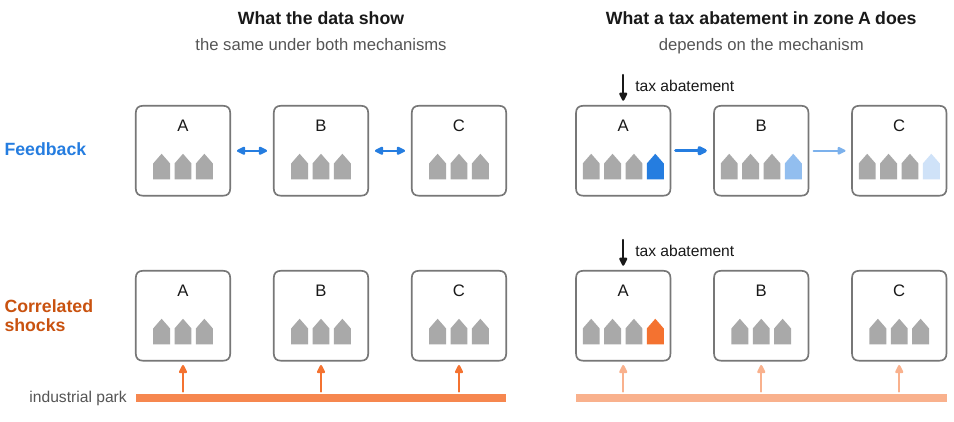}
\caption{Two mechanisms behind the same pattern. Each house stands for a warehouse. With feedback, zones respond to the warehouses next door. With correlated shocks, they share an advantage that the data do not record, such as an industrial park. The colored houses are added after a tax abatement in zone A, and lighter shades stand for smaller changes.}
\label{fig:mechanisms}
\end{figure}

Local conditions can change in two ways.
More trucking firms may settle in a zone, which is a change in the recorded conditions.
Expected counts then change through $g$, and this response is the same under both mechanisms (Corollary~\ref{cor:responses}).
A tax abatement, in contrast, makes one site more profitable while the recorded conditions stay as they are.
With feedback, neighboring zones react to the additional warehouses at this site, and with correlated shocks alone they do not. Figure~\ref{fig:mechanisms} shows the difference.

Suppose that an abatement in zone $j$ would attract one more warehouse if no other zone reacted.
It raises $a_j$ in \eqref{eq:profit} by $\psi$, which adds one unit to the equation of zone $j$, and it leaves all other advantages and the distribution of the shocks unchanged.
Expected counts then change by $R_\rho e_j$, where the vector $e_j$ has a one for zone $j$ and zeros elsewhere.
Part of this change returns to zone $j$ through its neighbors.
For a site chosen at random among the $N$ zones, the expected change in all other zones together is
\begin{equation}
\label{eq:tau}
\tau(\rho)=\frac1N\sum_{j=1}^N\sum_{i\ne j}(R_\rho)_{ij}=\frac{1}{1-\rho}-\frac{\tr R_\rho}{N},
\end{equation}
because each row of $W$ sums to one, so that each row of $R_\rho$ sums to $1+\rho+\rho^2+\cdots=1/(1-\rho)$.
The trace $\tr R_\rho$ is the sum of the diagonal entries.
The quantity $\tau$, called the outside multiplier, is zero when $\rho=0$, whatever the value of $\lambda$.
It applies only to measures that change profits, since a public warehouse that leaves them unchanged may simply displace a private one.
It is also a partial multiplier.
The establishments of other sectors are covariates and are held fixed, so carriers or wholesalers that follow the new warehouses and attract further ones are not counted.
And the measure is assumed to act on one zone only: a project that changes access or land supply in several zones at once, as an interchange or a logistics park may, shifts their equations directly under either mechanism and is not described by $\tau$.

The multiplier matters for the appraisal of a project.
Let $b$ be the value of one warehouse to the region and $c_0$ the cost of an abatement that adds one unit to the equation of a zone.
On average over sites, the region gains $1/(1-\rho)$ warehouses, including those at the site itself.
The project then pays on average if
\begin{equation}
\label{eq:bc}
\frac{b}{c_0}>1-\rho .
\end{equation}
With $\rho=0.2$, for example, the value of the warehouse attracted directly needs to cover only 80\% of the cost.
Without feedback it must cover the cost in full.
For a particular site $j$, one divided by the $j$th column sum of $R_\rho$ takes the place of $1-\rho$, because some zones have more influence on their neighbors than others.
The comparison leaves out what a fuller appraisal would count, such as abatements claimed by firms that would have come anyway, warehouses that only move from other zones, and costs that fall on neighboring jurisdictions.

\subsection{Covariates passed over a graph}
\label{sec:network}

In the SDM, one more trucking firm has the same effect whether a zone has five or fifty of them.
A graph network lets the data determine the shape of this response.
It can also take in covariates from zones farther away, one step along the graph with each layer.
The paper uses the additive form
\begin{equation}
\label{eq:net}
g=\alpha+\sum_{h=0}^{L}W^hX\beta_h+Z\gamma+\sum_k f_k(x_k)+\sum_{h=1}^{L}W^h\sum_k\phi_{hk}(x_k),
\end{equation}
where $\alpha$ is an intercept or a set of year effects, $x_k$ contains the counts of sector $k$, and multiplying by $W^h$ takes averages over the zones that can be reached in $h$ steps.
The functions $f_k$ and $\phi_{hk}$ add curvature to the linear terms.
Each is a neural network with one hidden layer that is applied to every entry of $x_k$.
Since the terms are added up, the contribution of each sector is easy to inspect \citep{agarwal2021neural}.
The number $L$ is called the reach of the network, which the machine learning literature calls the number of hops or the receptive field, and the number of hidden units in each function is its width.
With $L=1$ and without the nonlinear terms, \eqref{eq:net} is the linear function of Section~\ref{sec:panel}.
With the nonlinear terms, the SDM becomes the graph-network SDM (GN-SDM), and the SDEM becomes the GN-SDEM.

Equation \eqref{eq:net} is a restricted graph neural network, and the restriction is deliberate.
It applies a separate function to each sector and averages the results over the zones $h$ steps away with the fixed weights $W^h$, so that the nonlinearity lies in the response to each sector and not between the steps along the graph, as in networks with linear propagation \citep{wu2019simplifying,gasteiger2019predict}.
This form suits panels of 94 to 289 zones, keeps the effect of each sector in closed form, and lets the reach enter as a single number, which is the quantity that the identification results of Section~\ref{sec:ident} depend on.
Theorems~\ref{thm:exchange} to~\ref{thm:twographs} do not depend on the additive form and hold for any covariate function.
The application also fits networks in which covariates interact, with one or two message-passing layers that average over neighbors as in \citet{hamilton2017inductive}, but only to compare predictions (Section~\ref{sec:validation}), and it estimates no graph convolution or attention network.
Attention layers, which weight neighbors by their covariates \citep{velickovic2018graph}, are covered by the theorems too, but weights computed from the outcomes themselves are not, because the model would no longer be linear in them.

\begin{table}[!htbp]
\centering
\small
\caption{Parts of the spatial Durbin model and their counterparts in graph networks}
\label{tab:terms}
\begin{tabular}{@{}>{\raggedright\arraybackslash}p{0.19\linewidth}>{\raggedright\arraybackslash}p{0.15\linewidth}>{\raggedright\arraybackslash}p{0.26\linewidth}>{\raggedright\arraybackslash}p{0.31\linewidth}@{}}
\toprule
Part & In the SDM & In a graph network & Why it matters \\
\midrule
Sectors in the zone & $X\beta$ & Linear terms and $f_k$ & Allows for curvature in local responses \\
Sectors in adjacent zones & $WX\theta$ & One message-passing layer, $\phi_{1k}$ & Reproduces the nearest part of the spillover field \\
Sectors farther away & Excluded & Further layers, $W^h\phi_{hk}$ & Each step removes evidence about feedback (Proposition~\ref{prop:depth}) \\
Fixed attributes of adjacent zones & Excluded & Often included among the inputs & Including them removes evidence at unchanged reach \\
Feedback & $R_\rho$ & Values passed on without end & Determines how neighbors respond when one site becomes more profitable \\
Correlated shocks & Excluded & Error filter $R_\lambda$ & Implies the same covariance as feedback \\
Training criterion & Likelihood & Likelihood or squared error & Squared error distorts feedback if neighbors' outcomes are inputs (\ref{app:training}) \\
\bottomrule
\end{tabular}
\end{table}

Table~\ref{tab:terms} places the parts of the SDM next to their counterparts in graph networks, where one step of averaging over neighbors is called a message-passing layer.
\citet{villarraga2025designing} draw a similar parallel for discrete choice.
Feedback amounts to passing values on along the graph without end, with a weight that shrinks by the factor $\rho$ at each step.
\citet{gasteiger2019predict} use the same kind of operator, known as personalized PageRank, to spread the output of a neural network over a graph.
In \eqref{eq:net}, the sectors of neighboring zones enter but their fixed attributes do not.
Part of the evidence about feedback rests on this exclusion, as Section~\ref{sec:reach} shows.

The effects of a covariate remain easy to compute.
In a given year, the derivatives of expected counts with respect to sector $k$ in every zone are
\begin{equation}
\label{eq:impacts}
\frac{\partial m}{\partial x_k^\top}=R_\rho\Bigl[\diag\{\beta_{0k}+f_k'(x_k)\}+\sum_{h=1}^{L}W^h\diag\{\beta_{hk}+\phi_{hk}'(x_k)\}\Bigr],
\end{equation}
where $\diag\{\cdot\}$ is the diagonal matrix with the given entries and a prime denotes a derivative.
Averages of the diagonal entries and of the column sums off the diagonal are the direct and indirect effects of \citet{lesage2009introduction}.
Since the terms are added up, the same expression with differences in place of derivatives is exact for a finite change.

\section{Identification and inference}
\label{sec:ident}

This section asks what location data can reveal about the two mechanisms, first with one graph for both and then with a graph for each.
It separates what no amount of data can reveal from what a given panel leaves uncertain.
On one graph with a free covariate function, the mechanisms are not identified (Section~\ref{sec:exchange}).
A restriction can identify feedback (Section~\ref{sec:reach}), but the identification may be weak, so that no test can avoid frequent errors in a panel of realistic size (Sections~\ref{sec:evidence} and~\ref{sec:depth}).

\subsection{What a common graph identifies}
\label{sec:exchange}

With feedback, everything that attracts warehouses to a zone is passed on to its neighbors, the recorded advantages in $g$ as well as the shocks in $U$.
With correlated shocks alone, only the shocks are passed on.
The difference disappears if the covariate function itself contains what feedback would have passed on.
For example, a zone next to many trucking firms may have warehouses because these firms attract warehouses to their own zone, which in turn attract others, or because the firms serve both zones directly.
Theorem~\ref{thm:exchange} shows that the two explanations can fit the data equally well.
It compares structures $(\rho,\lambda,g)$, each of which consists of a feedback coefficient, a shock coefficient and a covariate function.
Two structures are called observationally equivalent if they give $Y$ the same conditional distribution given the covariates and the graph, and feedback is said to be identified in a class of structures if all equivalent structures in the class have the same $\rho$.

\begin{theorem}[Exchange]
\label{thm:exchange}
Take $\rho$, $\lambda$ and $g$ from \eqref{eq:general}, and define $\tilde g=g+(\rho-\lambda)q$.

(a) The structures $(\rho,\lambda,g)$ and $(\lambda,\rho,\tilde g)$ give $Y$ the same conditional distribution.
This holds for every distribution of $U$ with conditional mean zero.

(b) Suppose that shocks are uncorrelated across zones and have positive variances, which may be unknown and may differ between zones and years, and that some pair of zones is more than one step apart.
Then no other structure of the form \eqref{eq:general} with such shocks gives $Y$ the same conditional mean and covariance.
\end{theorem}

\begin{proof}[Proof of part (a)]
Since $W$ has nonnegative entries and rows that sum to one, the series $R_r=\sum_{h\ge0}r^hW^h$ converges for $|r|<1$ and equals $A_r^{-1}$.
As power series in the same matrix, $R_\rho$ and $R_\lambda$ commute.

Under the structure $(\rho,\lambda,g)$, multiplying \eqref{eq:general} by $R_\rho$ gives
\begin{equation*}
Y=R_\rho\,g+R_\rho R_\lambda U=m+R_\rho R_\lambda U .
\end{equation*}
The structure $(\lambda,\rho,\tilde g)$ is \eqref{eq:general} with $\lambda$ in place of $\rho$, $\rho$ in place of $\lambda$ and $\tilde g$ in place of $g$, that is, $A_\lambda Y=\tilde g+R_\rho U$.
Multiplying by $R_\lambda$ gives
\begin{equation*}
Y=R_\lambda\,\tilde g+R_\lambda R_\rho U .
\end{equation*}
The definition of $m$ implies $A_\rho m=g$, that is, $m=g+\rho\,Wm=g+\rho\,q$.
Therefore
\begin{equation*}
A_\lambda m=m-\lambda\,Wm=g+(\rho-\lambda)\,q=\tilde g .
\end{equation*}
Hence $R_\lambda\,\tilde g=m$, and since $R_\lambda R_\rho=R_\rho R_\lambda$, the second structure also gives $Y=m+R_\rho R_\lambda U$.

Given $X$, $Z$ and the graph, $Y$ is thus the same function of $U$ under both structures.
Its conditional distribution is therefore the same for every distribution of $U$.
\end{proof}

Part (b) is proved in \ref{app:proofs}.
The covariance of $Y$ depends on the two coefficients only through $A_\rho A_\lambda=I-(\rho+\lambda)W+\rho\lambda W^2$.
The data therefore reveal their sum and their product, and hence the two values, but not which of them is feedback.
Part (a) is the reduced form $Y=m+R_\rho R_\lambda U$, in which the two filters enter symmetrically, read as a structure of its own.
It was known for models without covariates \citep{lee2010efficient} and, in the form of an SDEM with further lags, for a spatial lag model with linear covariates \citep{cook2020model}.
With linear covariates and $\rho=0$ it is the statement that a spatial error model can be written as an SDM with a common-factor restriction \citep{burridge1981testing,anselin1988spatial}.
What Theorem~\ref{thm:exchange} adds is that the exchange holds for any covariate function and any distribution of the shocks, and that part (b) rules out a third structure.

Part (b) depends on what is assumed about the shocks.
Without any restriction on their covariance, every feedback value $r$ fits the data, with covariate function $A_rm$ and shocks $A_r(Y-m)$.
Both parts are static, in that feedback and shocks act within the period of observation, and the dynamic models of Section~\ref{sec:zeros} are not covered by them.

\begin{corollary}[Two kinds of change]
\label{cor:responses}
The structures $(\rho,\lambda,g)$ and $(\lambda,\rho,\tilde g)$ have the same conditional mean function.
The response of expected counts to any change in the covariates is therefore the same, within and across zones.
One unit added to the equation of zone $j$ changes expected counts by $R_\rho e_j$ under the first structure and by $R_\lambda e_j$ under the second.
\end{corollary}

The first part agrees with \citet{burridge2016group}, who find similar spillovers in the SDM and the SDEM.
Section~\ref{sec:sectors} shows both parts in the Texas data.

\subsection{When feedback is identified}
\label{sec:reach}

One way to say which of the two values is feedback is to exclude one of the two covariate functions.
Let $\mathcal G$ be the set of covariate functions that the analyst admits.
Under the conditions of Theorem~\ref{thm:exchange}(b), feedback is identified if and only if $\rho=\lambda$ or
\begin{equation}
\label{eq:exclude}
g+(\rho-\lambda)\,q\notin\mathcal G .
\end{equation}
The analyst can meet this condition by limiting reach, the number of steps over which covariates may act directly.
Let $\mathcal H_L$ contain every function whose value for a zone depends only on covariates of zones within $L$ steps, the zone itself included.

\begin{proposition}[Reach and other restrictions]
\label{prop:local}
Let the conditions of Theorem~\ref{thm:exchange}(b) hold.
(a) If $\mathcal G=\mathcal H_L$, feedback is identified if and only if $\rho=\lambda$ or $q\notin\mathcal H_L$.
(b) If $\mathcal G$ is a proper subset of $\mathcal H_L$, the condition $q\notin\mathcal H_L$ is sufficient but in general not necessary.
\end{proposition}

Feedback carries the effect of a covariate over any number of steps, so $q$ usually lies outside $\mathcal H_L$.
In the linear SDM, $g=\alpha+X\beta+WX\theta+Z\gamma$ and the spillover field is, up to a constant,
\begin{equation}
\label{eq:spill}
q=WX\beta+W^2R_\rho X(\rho\beta+\theta)+WR_\rho Z\gamma .
\end{equation}
The first term is already part of the SDM.
Feedback is therefore identified by two assumptions, namely that sectors two or more steps away have no direct effect and that the fixed attributes of other zones have none either.
Studies of peer effects rely on an assumption like the first \citep{bramoulle2009identification}.
A graph network with two or more layers gives it up, and Section~\ref{sec:depth} measures what this costs.
The second assumption is mostly a choice of regressors, since a neighbor's highway access lies only one step away.
For a given true structure, adding such attributes can only weaken the evidence, even though the reach stays the same.

A second way looks at the shocks and leaves the covariate function free.
Some shared advantages last, such as land supply and zoning, while others pass, such as the demand of a single year, and the two kinds may spread differently across zones.
Let $R_{\lambda_\mu}\mu\one_T^\top+R_{\lambda_\varepsilon}\varepsilon$ replace the shock part $R_\lambda U$ of \eqref{eq:general}, so that persistent effects and yearly shocks have separate coefficients \citep{baltagi2013generalized}.
Feedback still enters as in \eqref{eq:general}, which means that it acts within the year and with the same coefficient on both kinds of shock.

\begin{proposition}[Persistent and yearly shocks]
\label{prop:shocks}
Let the data follow this model, and let $\mu$ and $\varepsilon$ be uncorrelated with each other and across zones, with positive variances that do not change over time, and let some pair of zones be more than one step apart.
Let $\varepsilon$ be uncorrelated over years and $T\ge2$, or let it follow a first-order autoregressive process with the same coefficient in every zone and $T\ge3$.
If $\lambda_\mu\ne\lambda_\varepsilon$, feedback is identified without any restriction on the covariate function.
\end{proposition}

In this model feedback passes on whatever attracts warehouses to a zone, whether it lasts or not.
The coefficient that persistent and yearly shocks have in common is therefore feedback.
The data can also confirm that $\lambda_\mu$ and $\lambda_\varepsilon$ differ, whereas they cannot confirm a limit on reach.
However many years a panel covers, though, it shows the persistent part only once for each zone, so this evidence can be weak. The zone effects may be related to the covariates, because the free covariate function absorbs the relation, but they have to be treated as random.
Zone fixed effects remove the persistent part from the data and close this route.
\citet{baltagi2016random} identify the spatial lag in such a model from the covariates of neighbors and of their neighbors, and \citet{lee2012spatial} also allow for identification from the covariance of the outcomes.
\citet{graham2008identifying} uses restrictions on conditional variances in a similar way to identify social interactions.
Proposition~\ref{prop:shocks} shows when this works on a single graph, and Section~\ref{sec:both} uses it as a second test of feedback.

The proposition rests on two premises that the data cannot confirm.
One is the form of the shock filters, since a factor $I-aW$ common to both could not be distinguished from feedback with $\rho=a$.
The other is that feedback is complete within the year.
Warehouses are durable, however, and their counts adjust slowly (Section~\ref{sec:zeros}).
Suppose that feedback works through the counts of the previous year, so that the counts $Y_t$ of year $t$ follow $Y_t=\phi Y_{t-1}+\rho_1WY_{t-1}+g+\mu+\varepsilon_t$ with shocks that are independent across zones.
The persistent effects then reach the counts through $(I-\phi I-\rho_1W)^{-1}$, that is, with the long-run coefficient $\rho_1/(1-\phi)$, whereas the shock of a year enters the counts of that year without any spatial filter.
In a numerical example with the persistence of the Texas panels, the static model fitted to such data returns a large $\lambda_\mu$, a small $\lambda_\varepsilon$ and a common coefficient near zero (\ref{app:computation}).
It thus reports correlated persistent shocks and no feedback, although the truth is the reverse.
Proposition~\ref{prop:shocks} therefore identifies feedback within the year, and a finding of none leaves open feedback that builds up over several years.

The SDM relies on the first way.
Proposition~\ref{prop:local} refers to all possible values of the covariates, but a single panel contains only some of them, and a very flexible function could reproduce $q$ at these values even if its reach is short.
The evidence therefore has to be measured for the class of functions that is fitted.

\subsection{How well can a panel distinguish the mechanisms?}
\label{sec:evidence}

Even if warehouses cluster because firms respond to each other, a model in which they only share advantages may fit the counts almost as well. To measure how much evidence a panel contains, the true structure is compared with structures in which the two coefficients are exchanged and the covariate function is $g+(\rho-\lambda)v$.
Here $v$ takes the place of the spillover field $q$ in Theorem~\ref{thm:exchange} and ranges over a linear space $\mathcal D$ such that $\mathcal G$ contains $g+\mathcal D$.
In the linear SDM, $\mathcal D$ is the span of the regressors.

\begin{theorem}[Evidence]
\label{thm:evidence}
Let the rows of $U$ be independent $N(0,\Omega)$ with $\Omega$ positive definite, and let $\norm{B}_\Omega^2=\tr(B\Omega^{-1}B^\top)$.
Given the covariates, the Kullback--Leibler divergence between the true and the exchanged distribution of $Y$, in either direction, and the smallest average of the two error probabilities of a test between them are
\begin{equation}
\label{eq:kl}
K(v)=\tfrac12(\rho-\lambda)^2\,\norm{A_\rho(q-v)}_\Omega^2,\qquad p(v)=\Phi\bigl(-\sqrt{K(v)/2}\bigr),
\end{equation}
where $\Phi$ is the standard normal distribution function.
The closest exchanged structure has divergence $K_*=\min_{v\in\mathcal D}K(v)$ and is found by generalized least squares of $A_\rho q=Wg$ on $A_\rho\mathcal D$.
\end{theorem}

The divergence is a standard tool for designing experiments that discriminate between two models \citep{atkinson1975design,lopezfidalgo2007optimal} and for choosing between spatial models \citep{liu2019likelihood}.
Here it is zero if $v=q$, so evidence about feedback comes only from the part of $q$ that $\mathcal D$ cannot reproduce. In the linear SDM this part reflects, for example, trucking firms two or more zones away, which have no direct effect by assumption.
An average error of 50\% is a coin toss, and an error of 5\% requires $K_*=5.41$.
The test in question is the most powerful one, the likelihood ratio between the two fully specified structures, and an analyst who has to estimate their parameters cannot do better with the same panel.
Evaluated at estimates, its error is neither the probability of feedback nor a test of $\rho=0$.
It is conditional on the normal model and on the estimates, and because $K_*$ is a quadratic form in them, plugging them in tends to overstate the evidence.

The same limits apply to prediction and to counts (\ref{app:proofs}).
For any division of the panel into observed and target outcomes, the true structure exceeds the exchanged one in expected joint log predictive score by at most $K(v)$, so accurate forecasts of warehouse counts cannot settle the mechanism when $K_*$ is small.
If $Y$ is latent and the same thresholds turn it into a count under both structures, as in the spatial count models of \citet{castro2012latent} and \citet{narayanamoorthy2013accommodating}, the exchange remains exact and no test has an average error below $p(v)$.
The exchange is no longer exact if firms respond to the realized counts of neighbors (Section~\ref{sec:zeros}).

\subsection{Network reach and the precision of the multiplier}
\label{sec:depth}

With a second layer, a graph network lets trucking firms two zones away affect a zone directly, and their effect no longer shows that warehouses attract warehouses.
Each further layer removes more of this evidence.

\begin{proposition}[Reach and sample size]
\label{prop:depth}
Suppose that the network can pass its output $d$ more steps along the graph and add the results, so that $\mathcal G$ contains $g+\sum_{s=1}^{d}c_sW^{s}g$ for all real $c_s$.
Then
\begin{equation}
\label{eq:depth}
K_*\le\tfrac12(\rho-\lambda)^2\rho^{2d}\,NC_g^2,
\end{equation}
where $C_g^2$ is the largest value of $g_i\Omega^{-1}g_i^\top$ over zones.
A test with an average error of $\alpha<1/2$ needs at least $4z_{1-\alpha}^2/\{(\rho-\lambda)^2\rho^{2d}C_g^2\}$ zones, where $z_{1-\alpha}$ is the standard normal quantile.
\end{proposition}

Each step multiplies this lower bound by $1/\rho^2$, which is 11 at $\rho=0.3$, so the number of zones needed grows at least exponentially with the number of steps.
The power of $\rho$ in \eqref{eq:depth} cannot be improved in general (\ref{app:proofs}), but at a given $\rho$ the evidence can fall faster, because the bound uses one particular choice of the weights $c_s$.
The bound holds for every architecture that can form these averages, whatever else it contains.
In the limit, a network that ends by spreading its output with the weights of personalized PageRank \citep{gasteiger2019predict} and a free coefficient can represent $R_\rho h$ for any function $h$ of a zone's own covariates.
If the true covariate function is of this kind and shocks are independent across zones, the exchanged function $\tilde g=R_\rho g$ belongs to the class, $K_*=0$, and reach is no restriction at all.
If there is no feedback, $q=Wg$, and a single step leaves no evidence at all.
Evidence from covariates that the network does not pass on, such as the fixed attributes in \eqref{eq:net}, survives any number of steps.
Greater width can also lower $K_*$, but it removes the false feedback that a linear model reports when $g$ is curved (Section~\ref{sec:networksim}).
Little evidence about the mechanism also limits what a planner can learn about the development that a subsidized site brings to other zones.
\begin{corollary}[Precision of the multiplier]
\label{cor:precision}
Take a pair of structures as in Theorem~\ref{thm:evidence}, let $\Delta=|\tau(\rho)-\tau(\lambda)|$, and let $p$ be the average error in \eqref{eq:kl}.
Every estimator of the outside multiplier has an expected absolute error of at least $p\Delta$ under one of the two structures.
\end{corollary}

In a panel with little evidence, a precise estimate of the multiplier can therefore only come from an assumption that excludes the other mechanism.

\subsection{Why the usual estimate looks precise}
\label{sec:info}

The SDM usually estimates feedback with a small standard error, and a planner may read this as clear evidence that warehouses attract warehouses.
The evidence has two sources \citep{lee2004asymptotic}.
One is the conditional mean, because trucking firms two zones away affect a zone only if warehouses attract warehouses (Section~\ref{sec:reach}).
The other is the covariance, because with feedback, zones that have more warehouses than their covariates predict tend to be neighbors.
An unrecorded industrial park that two zones share has the same effect, but the SDM assumes that shocks are independent and counts it as feedback.

\begin{proposition}[Sources of information]
\label{prop:info}
In the SDM with normal shocks, the Fisher information about $\rho$ when all other parameters are estimated is $I_\rho=I_\mu+I_C$.
The conditional mean supplies $I_\mu=\norm{q-\Pi q}_\Omega^2$, where $\Pi q$ is the projection of $q$ on the regressors in this norm, and the covariance supplies $I_C$.
If $\lambda$ is estimated as well, $I_C$ falls to $I_{C\mid\lambda}$, which is of order $\rho^2$ for small $\rho$ (\ref{app:proofs}).
\end{proposition}

Once the analyst allows for shared advantages, the covariance says almost nothing about feedback, in line with Theorem~\ref{thm:exchange}.

\begin{proposition}[Correlated shocks reported as feedback]
\label{prop:kappa}
Let the data follow \eqref{eq:general} with shock coefficient $\lambda$, a covariate function in the linear class of the SDM, and rows of $U$ that are uncorrelated and have the same covariance matrix $\Omega$.
In large samples, that is, at the value where its expected score is zero for the given covariates and graph, the SDM reports $\rho+\kappa\lambda+O(\lambda^2)$ as feedback, with $\kappa$ given in \eqref{eq:kappa}.
If there is no feedback, $\kappa=I_C/I_\rho$.
\end{proposition}

Suppose that warehouses cluster only because neighboring zones share advantages.
The SDM then reports the share $I_C/I_\rho$ of a small correlation of shocks as feedback, which is more than 99\% in the three Texas areas (Section~\ref{sec:texasinfo}).
\citet{cook2020model} find the same error in simulations.
A planner who relies on the estimate would expect a subsidized site to draw warehouses into nearby zones, although none would come.

\subsection{Different graphs for feedback and shocks}
\label{sec:graphs}

Giving each mechanism its own graph seems a natural way out.
Carriers save on the road, so feedback may follow truck travel times, while a land release affects adjacent parcels, so shocks may follow shared borders.
Let feedback follow the weight matrix $W$ and shocks the weight matrix $V$, both row-normalized,
\begin{equation}
\label{eq:two}
(I-\rho W)\,Y=g(X,Z)+(I-\lambda V)^{-1}U .
\end{equation}
Exchanging the coefficients alone now changes the covariance of warehouse counts.
But the data do not say which mechanism uses which graph, and the graphs can change roles along with the coefficients.

\begin{theorem}[Exchange on two graphs]
\label{thm:twographs}
Let $m=(I-\rho W)^{-1}g$ be the conditional mean in \eqref{eq:two} and let $\check g=g+\rho Wm-\lambda Vm$.

(a) The structure in which feedback follows $V$ with coefficient $\lambda$, shocks follow $W$ with coefficient $\rho$, and the covariate function is $\check g$ has the same conditional mean $m$.
If $WV=VW$, it gives $Y$ the same conditional distribution for every distribution of $U$ with conditional mean zero.

(b) Let the rows of $U$ be independent $N(0,\Omega)$.
If the covariate function of the reversed structure is $\check g-\delta$, the divergence of its distribution of $Y$ from that of \eqref{eq:two} is
\begin{equation}
\label{eq:kltwo}
K=\tfrac12\norm{(I-\rho W)\delta}_\Omega^2+K_{WV},
\end{equation}
where $K_{WV}$ equals $T\rho^2\lambda^2\,\norm{\sym(WV-VW)}^2$ up to terms of higher order in $\rho$ and $\lambda$, with $\sym M=(M+M^\top)/2$ and the Frobenius norm $\norm{\cdot}$.
\end{theorem}

Each coefficient stays with its graph, and it is the mechanisms that change places.
Shared borders, for example, have the same coefficient whether firms respond to warehouses across the border or the two sides only share the same land.
The data show how strong the dependence along each graph is, but as long as it is weak they say little about its cause.
In \eqref{eq:kltwo}, the difference between the graphs contributes only $K_{WV}$, which is of fourth order in the coefficients and never exceeds 0.003 in the three Texas areas, where the product $|\rho\lambda|$ is at most 0.0062.
With coefficients of 0.3 on both graphs its leading term would be about two hundred times as large, so where both kinds of dependence are strong the assignment of the graphs can be tested without any restriction on the covariates.
The first term again comes from restrictions on the covariate function and shrinks with additional layers as in Proposition~\ref{prop:depth} (\ref{app:proofs}).
With $W=V$ the theorem reduces to Theorems~\ref{thm:exchange}(a) and~\ref{thm:evidence}.

Fixing the roles of the graphs in advance helps only if no shocks follow the feedback graph.
A test of $\rho=0$ in \eqref{eq:two} shows whether dependence follows $W$ beyond what $V$ explains, and the model calls such dependence feedback.
If there is no feedback but unrecorded industrial parks link zones along $W$, at least 93\% of a small correlation of these shocks is reported as feedback in the three Texas areas (\ref{app:proofs}).
Allowing shocks to follow $W$ as well avoids this error and leads back to Theorem~\ref{thm:exchange}, where the two mechanisms share a graph.

\subsection{Confidence sets for feedback}
\label{sec:fit}

A planner needs to know which values of feedback the data allow when shared advantages are not ruled out.
The models are estimated by maximum likelihood (\ref{app:computation}).
Each value of $\rho$ is tested with a likelihood ratio that leaves $\lambda$ free, and the values that are not rejected at the 5\% level form the confidence set.
The usual critical values can mislead, because the information matrix can be close to singular near $\rho=\lambda$ \citep{rotnitzky2000likelihood} and because warehouse counts change slowly and vary far more in some zones than in others.
The reference distribution therefore comes from a wild bootstrap that gives the shocks of each zone one random sign for all years \citep{cameron2008bootstrap}.
It assumes that zones are independent once the filters are removed and that the shocks of a zone are symmetric about zero, in which case it approximates a randomization test.
It matters most in the model with both coefficients.
Gaussian maximum likelihood is in general inconsistent when variances differ across zones \citep{lin2010gmm}.
For the SDM the effect is small in these panels (\ref{app:proofs}), but the same distortion of the score weighs far more against the little information that the covariance holds about the division of $\rho+\lambda$ (Proposition~\ref{prop:info}), so the point estimates of that model are reported without being interpreted.
With $\lambda=0$ the procedure gives the set for an analyst who keeps the assumption of the SDM, and applied to $\rho+\lambda$ it gives a set for the sum, which measures total dependence to first order.
Section~\ref{sec:simulation} examines the coverage of these sets.

\section{Simulations}
\label{sec:simulation}

Whether warehouses in Texas attract each other is unknown, so the application in Section~\ref{sec:texas} cannot show whether an estimate is right.
This section therefore generates panels in which the mechanism is known.
Three experiments examine the interval for feedback, the reach of a graph network, and graphs that are assigned to the wrong mechanism.

\subsection{Intervals for feedback}
\label{sec:coverage}

The first experiment keeps the covariates and contiguity graphs of the three areas (Section~\ref{sec:data}) and generates new outcomes from five processes.
In the first process warehouses attract each other, as in the SDM fitted to the data.
In the second they only share advantages, so shocks are correlated as in the SDEM that is closest to the first process (Theorem~\ref{thm:evidence}), and $\lambda$ equals the fitted $\rho$.
In the third each mechanism has half of the coefficient.
The last two repeat the first two with resampled residuals of the fitted SDM in place of normal shocks.
Each zone keeps its own residuals with one random sign, so these panels are as persistent and as uneven as the data.

\begin{table}[!htbp]
\centering
\footnotesize
\caption{Coverage of nominal 95\% intervals for the feedback coefficient (\%)}
\label{tab:coverage}
\setlength{\tabcolsep}{5pt}
\begin{tabular*}{\linewidth}{@{\extracolsep{\fill}}lcccccc@{}}
\toprule
 & \multicolumn{3}{c}{SDM, $\lambda=0$} & \multicolumn{3}{c}{$\lambda$ estimated} \\
\cmidrule(lr){2-4}\cmidrule(l){5-7}
Process & Houston & Austin & DFW & Houston & Austin & DFW \\
\midrule
Feedback & 94.8 & 92.2 & 94.2 & 96.2 & 96.7 & 96.0 \\
Correlated shocks & 8.5 & 87.2 & 0.0 & 95.7 & 95.7 & 95.1 \\
Half of each & 65.1 & 91.5 & 20.5 & 96.5 & 96.5 & 95.7 \\
Feedback, resampled residuals & 51.6 & 55.6 & 50.5 & 94.0 & 96.1 & 86.6 \\
Correlated shocks, resampled residuals & 35.1 & 49.8 & 11.7 & 93.0 & 96.8 & 89.5 \\
\midrule
Median width, normal shocks & 0.10 & 0.17 & 0.09 & 0.55 & 0.70 & 0.53 \\
Median width, resampled residuals & 0.10 & 0.18 & 0.09 & 0.36 & 0.46 & 0.33 \\
\bottomrule
\end{tabular*}
\par\medskip
\begin{minipage}{\linewidth}\footnotesize
The first five rows give percentages of 2,000 simulated panels, and the last two rows refer to the processes with feedback only. The interval of the SDM is the Wald interval. The other interval inverts the likelihood ratio with $\lambda$ free and uses the $\chi^2$ critical value. The standard error of a coverage rate is at most 1.1 percentage points. DFW stands for Dallas--Fort Worth.
\end{minipage}
\end{table}

Table~\ref{tab:coverage} shows that the interval of the SDM covers the true coefficient in 92\% to 95\% of panels if its assumptions hold.
If warehouses only share advantages, it contains the true value of zero in 9\% of the panels for Houston and in none of the 2,000 for Dallas--Fort Worth.
In these two areas an analyst would almost always report that warehouses attract each other, although they do not.
The interval also fails if feedback is the true mechanism but shocks behave as they do in the data, in which case it covers the truth in only about half of the panels, because the conventional standard error is too small by a factor of 2.2 to 2.7.

The interval that leaves $\lambda$ free covers the truth in at least 95\% of panels under all three processes with normal shocks.
The price is an interval that is four to six times as wide, because it does not rule out shared advantages.
With resampled residuals, its coverage in Dallas--Fort Worth falls to 87\% and 89\%.
The bootstrap of Section~\ref{sec:fit} repairs this and accepts the true coefficient in 97\% to 98\% of 150 further panels for each area and mechanism.
It also works at $\rho=\lambda$, where standard theory gives the least guidance (\ref{app:computation}).
If $\lambda=0$ is imposed, however, even the bootstrap rejects zero in half of the Dallas--Fort Worth panels in which warehouses only share advantages.
Resampling corrects the width of the interval, and the error that remains comes from the assumption of independent shocks.

\subsection{Network reach and false feedback}
\label{sec:networksim}

The second experiment asks what a graph network reports under each mechanism.
It uses the Houston graph and two standardized covariates, which can be read as the numbers of trucking firms and wholesalers in a zone (\ref{app:computation}).
Both matter in their own zone and in adjacent zones, and the effect of trucking firms is curved.
Warehouses attract each other (feedback, $\rho=0.3$), or they only share advantages (correlated shocks, $\lambda=0.3$).
In a third process, matched shocks, they also share advantages, but the covariates reach two zones and come as close as possible to reproducing feedback.
In a fourth, curvature only, nothing links the zones and the covariates matter only in their own zone.

\begin{figure}[!htbp]
\centering
\includegraphics[width=\linewidth]{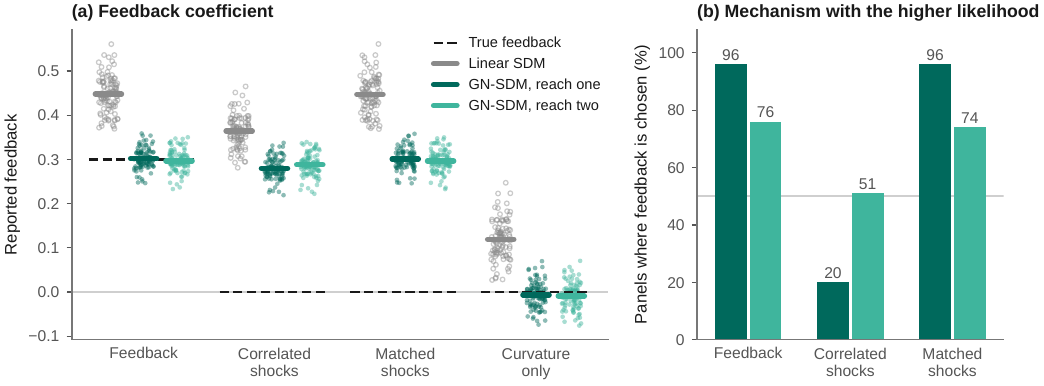}
\caption{Graph networks under four processes. (a) Feedback coefficient reported by the linear SDM and by GN-SDMs of reach one and two in 100 panels per process, with averages as bars. Dashed lines mark the true coefficient. (b) Share of panels in which the network with a feedback filter has a higher likelihood than the network of the same reach with an error filter.}
\label{fig:networks}
\end{figure}

Figure~\ref{fig:networks}a shows that flexible functions remove one source of false feedback.
With curvature only, the linear SDM reports feedback of 0.12 on average, because the curvature that it leaves out is clustered in space, while the networks report values within 0.01 of zero.
The false feedback that comes from shared advantages remains.
With correlated shocks the networks report 0.28 and 0.29, as Proposition~\ref{prop:kappa} leads one to expect.

An analyst could instead estimate one network with feedback and one with correlated shocks and keep the one with the higher likelihood (Figure~\ref{fig:networks}b).
Networks of reach one choose feedback in 96\% of panels when it exists and in 20\% when shocks are correlated.
With a second layer the shares are 76\% and 51\%, because trucking firms two zones away may then act directly and their effect no longer counts as evidence (Proposition~\ref{prop:depth}).
Too little reach leads to a different error.
With matched shocks, networks of reach one choose feedback in 96\% of panels, although there is none.
Networks of reach two choose it in 74\%, about as often as when it exists, and by Theorem~\ref{thm:evidence} no test can distinguish the two processes with an average error below 41\%.
The fit does not show which reach is right, since a second layer raises the log likelihood by about five units in all four processes.
What a network reports as feedback therefore depends on the reach that the analyst chooses.
The experiment has one graph, one strength of dependence and a fixed penalty, so it illustrates Proposition~\ref{prop:depth} for a single design and does not trace the rate of the bound.

\subsection{Graphs assigned to the wrong mechanism}
\label{sec:misassigned}

The last experiment asks whether it helps to give each mechanism its own graph.
It keeps the covariates of Dallas--Fort Worth, and all dependence between zones follows shared borders.
Either warehouses attract each other, as in the fitted SDM, or they only share advantages, as in the closest model without feedback.
A second graph links zones by approximate truck travel time (\ref{app:computation}) and plays no part in the data.
Four analysts choose graphs for the two mechanisms and test for feedback at the 5\% level with the bootstrap.

\begin{table}[!htbp]
\centering
\footnotesize
\caption{What four analysts report when all dependence follows shared borders}
\label{tab:misassigned}
\setlength{\tabcolsep}{4pt}
\begin{tabular*}{\linewidth}{@{\extracolsep{\fill}}llcccccc@{}}
\toprule
\multicolumn{2}{@{}l}{Graph chosen for} & \multicolumn{4}{c}{Panels in which feedback is reported (\%)} & \multicolumn{2}{c}{Average estimate of $\rho$} \\
\cmidrule(r){1-2}\cmidrule(lr){3-6}\cmidrule(l){7-8}
 & & \multicolumn{2}{c}{Normal shocks} & \multicolumn{2}{c}{Resampled residuals} & \multicolumn{2}{c}{Normal shocks} \\
\cmidrule(lr){3-4}\cmidrule(lr){5-6}\cmidrule(l){7-8}
Feedback & Shocks & Exists & Absent & Exists & Absent & Exists & Absent \\
\midrule
Borders & Travel time & 99 & 99 & 51 & 50 & 0.14 & 0.14 \\
Travel time & Borders & 5 & 6 & 7 & 7 & $-0.01$ & $-0.01$ \\
Borders & Borders & 7 & 5 & 5 & 3 & 0.08 & 0.03 \\
Borders & Both & 8 & 4 & 5 & 4 & 0.08 & 0.03 \\
\bottomrule
\end{tabular*}
\par\medskip
\begin{minipage}{\linewidth}\footnotesize
Exists and Absent refer to feedback in the simulated panels. Where it exists, $\rho=0.146$, and where it is absent, shocks are correlated along shared borders. Each entry is based on 250 panels with the design of Dallas--Fort Worth. Feedback is reported if the test rejects $\rho=0$ at the 5\% level with 199 bootstrap draws. The standard error of a share is at most 3.2 percentage points.
\end{minipage}
\end{table}

The first analyst lets feedback follow borders and shocks follow truck travel times.
With normal shocks this analyst reports feedback in 99\% of panels when it exists and in 99\% when it does not (Table~\ref{tab:misassigned}).
The estimate averages 0.14 in both cases, as \eqref{eq:kappav} predicts for panels without feedback.
With resampled residuals the shares are 51\% and 50\%.
The second analyst makes the opposite choice and reports feedback in 5\% to 7\% of the same panels, whether it exists or not.
The two reports differ only because the analysts assigned the graphs differently, as Theorem~\ref{thm:twographs} predicts.
The other two analysts let shocks follow the graph of feedback as well.
They rarely report feedback that does not exist, but they also miss it when it does.
The design is one of weak dependence, and the second graph plays no part in the data.
It therefore shows what a wrong assignment does, and it does not cover panels in which each mechanism follows its own graph with a large coefficient, where Theorem~\ref{thm:twographs} allows the assignment to be tested.

\section{Warehouse location in three Texas metropolitan areas}
\label{sec:texas}

\subsection{Data and benchmark models}
\label{sec:data}

The application uses the panels and contiguity matrices of \citet{wang2025examining} for 623 zones (ZIP Code Tabulation Areas) and the years 2003 to 2016.
The zones belong to three metropolitan areas in Texas, US: the port city of Houston, the large inland metropolis of Dallas--Fort Worth, and Austin, which has far fewer warehouses.
The outcome is the number of warehousing and storage establishments (NAICS 493) in a zone and year, from the ZIP Code Business Patterns of the US Census Bureau.
It is a stock, so yearly changes show net growth and do not separate openings from closures.
Seven covariates count establishments that make, carry or sell goods: manufacturers, air, water and truck carriers, wholesalers, retailers, and electronic shopping and mail-order houses (e-commerce for short).
Some of these counts are not exactly whole numbers, which does not affect the results (\ref{app:computation}).
Thirteen fixed attributes describe distances to the nearest highway, seaport, airport and intermodal terminal, population density, income, racial and ethnic composition, housing vacancy and internet access.
Zones are linked if they share a border or a corner, called a shared border for short.

The panels end in 2016 because many mini-storage businesses, which are part of the counts, were moved to other codes in 2017 \citep{wang2025examining}.
Since then the Census Bureau has also withheld counts below three \citep{census2024county}, which make up 65\% of the positive warehouse counts in the panels.

\begin{figure}[!htbp]
\centering
\includegraphics[width=\linewidth]{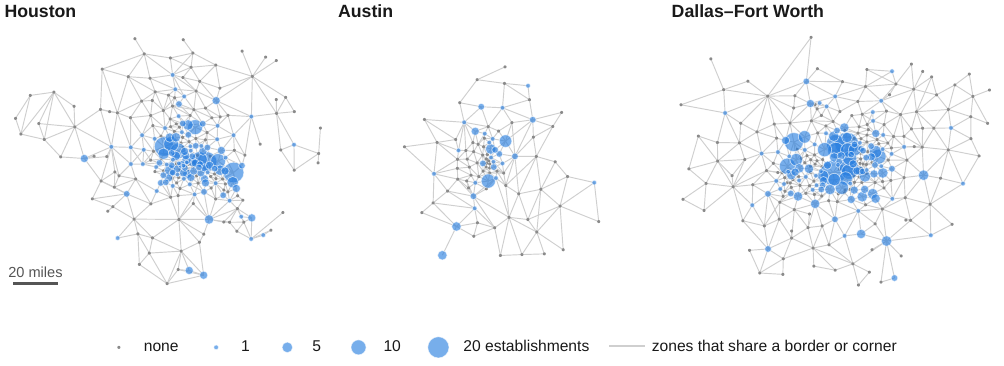}
\caption{Warehousing and storage establishments per zone in 2016 and links between zones that share a border. Zones are drawn at their internal points, and the three maps have the same scale.}
\label{fig:map}
\end{figure}

\begin{table}[!htbp]
\centering
\footnotesize
\caption{Warehouses and contiguity graphs in the three panels, 2003--2016}
\label{tab:panels}
\setlength{\tabcolsep}{4pt}
\begin{tabular*}{\linewidth}{@{\extracolsep{\fill}}lrrrrrrrrr@{}}
\toprule
 & & & \multicolumn{2}{c}{Total warehouses} & \multicolumn{5}{c}{Warehouses per zone and year} \\
\cmidrule(lr){4-5}\cmidrule(l){6-10}
Area & Zones & Links & 2003 & 2016 & Mean & SD & Max. & Zero (\%) & Same (\%) \\
\midrule
Houston & 240 & 647 & 212 & 315 & 1.08 & 2.24 & 20 & 60.1 & 80.8 \\
Austin & 94 & 251 & 39 & 63 & 0.56 & 1.34 & 11 & 73.0 & 86.6 \\
Dallas--Fort Worth & 289 & 794 & 316 & 437 & 1.29 & 2.94 & 29 & 62.4 & 81.5 \\
\bottomrule
\end{tabular*}
\par\medskip
\begin{minipage}{\linewidth}\footnotesize
Warehouses are warehousing and storage establishments. Links are pairs of zones that share a border. Same is the share of pairs of consecutive years with the same count in a zone.
\end{minipage}
\end{table}

Warehouses cluster in all three areas, most clearly in Houston and Dallas--Fort Worth (Figure~\ref{fig:map}), and in 2016 a tenth of the zones in each area held more than half of them.
Table~\ref{tab:panels} shows that more than 60\% of all counts are zero and that more than 80\% equal the count of the year before.

The benchmark is the published specification, a Gaussian SDM for levels with an intercept and no year effects.
Estimated again, it reproduces all 31 published parameters in each area to three decimals.
The published comparison of models does not include the SDEM, in which warehouses only share advantages.
With the same covariates, the Akaike criteria of the two models differ by less than half a point in every area, so the fit alone does not show whether warehouses attract each other.

\subsection{Information about feedback in the observed panels}
\label{sec:texasinfo}

\begin{figure}[!htbp]
\centering
\includegraphics[width=\linewidth]{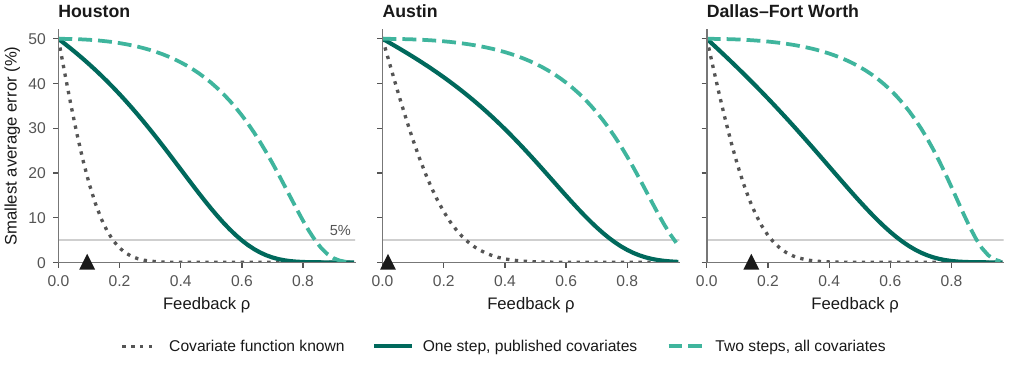}
\caption{Smallest average error of a test between feedback and correlated shocks as a function of the strength of feedback. The graph, the covariates and the fitted covariate function are those of each area. The triangle marks the absolute value of the SDM estimate and the horizontal line an error of 5\%.}
\label{fig:power}
\end{figure}

This section takes the SDM estimates as the truth and asks how often a test would confuse feedback with shared advantages.
Even the most powerful test, which knows every parameter of both models (Theorem~\ref{thm:evidence}), would err in 45\% of panels for Houston, 49\% for Austin and 40\% for Dallas--Fort Worth (Table~\ref{tab:evidence}), which is not far from the 50\% of a coin toss.
For Austin the main reason is an estimate close to zero, and in Houston, too, the dependence is so weak that its sum over the two mechanisms cannot be distinguished from zero (Section~\ref{sec:both}).
Dallas--Fort Worth is therefore the informative case.
These errors are conditional on the fitted model, in that they take the SDM estimates and normal shocks as given and come without an interval.
Over the bootstrap set for feedback in Dallas--Fort Worth, from 0.04 to 0.26, the error ranges from about 47\% to about 32\% (Figure~\ref{fig:power}).
An error of 5\% would take at least 47 independent panels like that of Dallas--Fort Worth or 154 like that of Houston, and more years for the same zones need not help as much.
It would also be reached if feedback were much stronger, with a coefficient of about 0.6 in Houston and Dallas--Fort Worth and 0.75 in Austin (Figure~\ref{fig:power}), so the result is one about weak dependence.

\begin{table}[!htbp]
\centering
\footnotesize
\caption{Smallest error of a test between feedback and shared advantages}
\label{tab:evidence}
\setlength{\tabcolsep}{4pt}
\begin{tabular*}{\linewidth}{@{\extracolsep{\fill}}lcccrrr@{}}
\toprule
 & \multicolumn{3}{c}{Smallest average error (\%)} & \multicolumn{3}{c}{Panels needed for an error of 5\%} \\
\cmidrule(lr){2-4}\cmidrule(l){5-7}
Covariates that may act directly & Houston & Austin & DFW & Houston & Austin & DFW \\
\midrule
Covariate function known & 19.2 & 45.7 & 12.9 & 4 & 236 & 3 \\
Zone's own covariates (lag model) & 26.4 & 49.1 & 25.4 & 7 & 5,590 & 7 \\
One step, sectors only (SDM) & 44.7 & 49.3 & 40.5 & 154 & 9,290 & 47 \\
One step, all covariates & 45.2 & 49.5 & 44.2 & 187 & 15,700 & 128 \\
Two steps, sectors only & 47.9 & 49.6 & 42.6 & 974 & 23,300 & 79 \\
Two steps, all covariates & 49.8 & 50.0 & 49.7 & 127,000 & $3.3\times10^{8}$ & 46,300 \\
\bottomrule
\end{tabular*}
\par\medskip
\begin{minipage}{\linewidth}\footnotesize
The SDM estimates are taken as the truth, and the rows differ in the covariates that the model without feedback may contain. In the row of the SDM, the sectors of adjacent zones act directly but their fixed attributes do not, and $K_*$ is 0.0354, 0.0006 and 0.1164. Letting the shock coefficient and the variances of the rival adjust leaves these values unchanged to four decimals. The row of the lag model starts from the estimates of a spatial lag model. Numbers of panels above 1,000 are rounded to three digits. DFW stands for Dallas--Fort Worth.
\end{minipage}
\end{table}

The evidence comes from the covariates that are not allowed to act directly.
If the covariate function were known, the error in Dallas--Fort Worth would be 13\%.
The SDM lets the sectors of adjacent zones act, such as trucking firms across the border, and this raises the error to 40\%.
If the fixed attributes of adjacent zones act as well, such as their highway access, it rises to 44\%.
A graph network with two layers that receives all covariates brings it to at least 49.7\%, and more than 46,000 panels would be needed in place of 47.
A second step for the sectors alone costs less, because the fixed attributes of other zones remain excluded.

The SDM nevertheless reports feedback with a small standard error, because it assumes that shocks are independent.
The covariates supply less than 1\% of its information about feedback (Proposition~\ref{prop:info}), and once $\lambda$ is estimated, the information for Dallas--Fort Worth falls from 1,850 to 18.
If warehouses only shared advantages, the SDM would report more than 99\% of a small correlation of shocks as feedback (Proposition~\ref{prop:kappa}).

\subsection{Both mechanisms on one graph}
\label{sec:both}
\label{sec:alternatives}

\begin{figure}[!htbp]
\centering
\includegraphics[width=\linewidth]{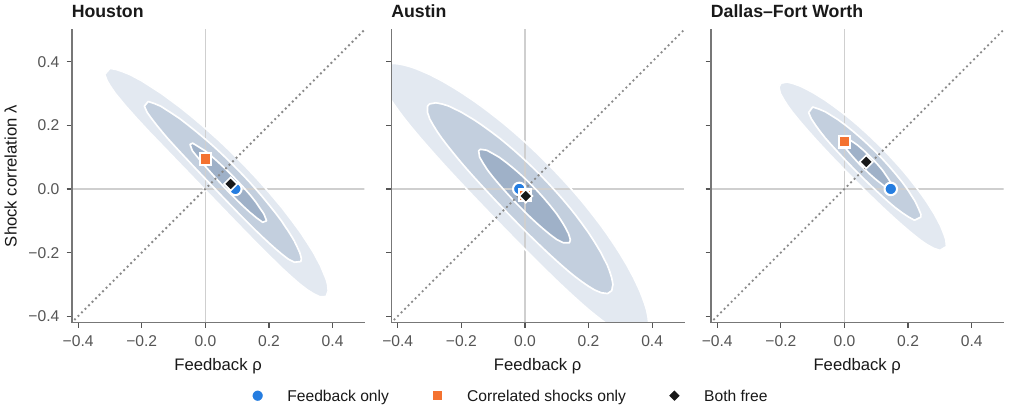}
\caption{Likelihood of feedback $\rho$ and shock correlation $\lambda$ in the published specification. Shaded areas are the values with likelihood-ratio statistics below the 50\%, 95\% and 99.9\% points of the $\chi^2$ distribution with two degrees of freedom. The dotted diagonal is $\rho=\lambda$. Exchanging the two coefficients reflects a point at the diagonal.}
\label{fig:lik}
\end{figure}

If feedback and shared advantages may both follow shared borders, the data mainly reveal the sum of their coefficients.
The likelihood in Figure~\ref{fig:lik} forms a ridge along lines of constant $\rho+\lambda$, because the covariance depends on the sum at first order and on its division only at second order.
A panel of this size therefore leaves open a wide range of divisions, and not only the two assignments of Theorem~\ref{thm:exchange}.

\begin{table}[!htbp]
\centering
\small
\caption{Feedback, correlated shocks, and both on the contiguity graph}
\label{tab:both}
\begin{tabular*}{\linewidth}{@{\extracolsep{\fill}}lccc@{}}
\toprule
 & Houston & Austin & Dallas--Fort Worth \\
\midrule
\multicolumn{4}{@{}l}{\emph{Feedback only (SDM)}} \\
Feedback $\rho$ & 0.094 & $-0.018$ & 0.146 \\
Conventional 95\% interval & $[0.04,\,0.15]$ & $[-0.10,\,0.07]$ & $[0.10,\,0.19]$ \\
Bootstrap 95\% set & $[-0.04,\,0.24]$ & $[-0.20,\,0.18]$ & $[0.04,\,0.26]$ \\
Akaike criterion & 8,920.21 & 2,766.47 & 11,401.18 \\
\midrule
\multicolumn{4}{@{}l}{\emph{Correlated shocks only (SDEM)}} \\
Shock correlation $\lambda$ & 0.094 & $-0.020$ & 0.148 \\
Akaike criterion & 8,920.69 & 2,766.44 & 11,400.76 \\
\midrule
\multicolumn{4}{@{}l}{\emph{Both mechanisms}} \\
Feedback $\rho$ & 0.080 & 0.003 & 0.068 \\
Shock correlation $\lambda$ & 0.016 & $-0.022$ & 0.085 \\
Bootstrap 95\% set for $\rho$ & $[-0.54,\,0.54]$ & $[-0.64,\,0.56]$ & $[-0.32,\,0.38]$ \\
Bootstrap 95\% set for $\rho+\lambda$ & $[-0.04,\,0.24]$ & $[-0.22,\,0.18]$ & $[0.04,\,0.26]$ \\
$p$-value for no feedback, $\rho=0$ & 0.45 & 0.98 & 0.47 \\
$p$-value for a zero sum, $\rho+\lambda=0$ & 0.224 & 0.873 & 0.009 \\
\midrule
\multicolumn{4}{@{}l}{\emph{Persistent and yearly shocks with separate coefficients}} \\
$\lambda_\mu$ for persistent shocks & 0.331 & $-0.368$ & 0.351 \\
$\lambda_\varepsilon$ for yearly shocks & 0.079 & $-0.005$ & 0.134 \\
Akaike criterion & 8,917.76 & 2,765.71 & 11,398.11 \\
Feedback $\rho$ when added & 0.040 & $-0.028$ & 0.041 \\
$p$-value for no feedback, $\rho=0$ & 0.72 & 0.83 & 0.66 \\
\bottomrule
\end{tabular*}
\par\medskip
\begin{minipage}{\linewidth}\footnotesize
All models contain the covariates of the published specification. The Akaike criteria can be compared with those in \citet{wang2025examining}. Bootstrap sets invert likelihood-ratio tests on a grid with steps of 0.02. Sets and $p$-values use 1,999 draws per tested value and one random sign per zone and draw.
\end{minipage}
\end{table}

For Dallas--Fort Worth the SDM reports feedback of 0.146, with a conventional interval from 0.10 to 0.19 (Table~\ref{tab:both}).
The zone-level bootstrap, which respects how slowly and unevenly the counts change, widens the interval to $[0.04,\,0.26]$.
Once shared advantages are admitted, the confidence set for feedback runs from $-0.32$ to $0.38$, and the absence of feedback is not rejected ($p=0.47$).
The point estimate of 0.068 should not be read as weaker feedback, because the same model returns 0.08 on average in simulated panels in which the true value is 0.146 (Table~\ref{tab:misassigned}).
For Houston and Dallas--Fort Worth the sets reach beyond the outermost region of Figure~\ref{fig:lik}, which means that at their ends the bootstrap critical value exceeds 13.8, the 99.9\% point of the $\chi^2$ distribution with two degrees of freedom. The Gaussian likelihood ratio is thus a blunt statistic for counts as persistent and uneven as these, and the width of the sets reflects this as well as the lack of information.
In every area the set for $\rho+\lambda$ is nearly the same as that for $\rho$ in the SDM, so that the coefficient of the SDM measures the two mechanisms together.
In Houston and Austin even their sum cannot be distinguished from zero.

Persistent and yearly shocks offer a second test (Proposition~\ref{prop:shocks}).
A model without feedback in which the two kinds have separate coefficients has the lowest Akaike criterion in every area.
In Houston and Dallas--Fort Worth persistent shocks are far more correlated across zones than yearly ones.
When feedback is added, its estimates are close to zero in all three areas, and they stay there if yearly shocks may also be correlated over time, as in \citet{lee2012spatial}.
This pattern has two readings.
Slowly changing attributes that neighboring zones share, such as land supply and land-use rules, would produce it.
So would feedback that takes years to work, because a static model then assigns the long-run coefficient to the persistent shocks (Section~\ref{sec:reach}).
The coefficient of 0.351 for Dallas--Fort Worth is in fact almost equal to the long-run feedback of 0.35 that the dynamic SDM implies (Section~\ref{sec:zeros}).
The test therefore speaks only to feedback within the year, and it has little power even for that.
If the covariate function is left free, even an optimal test between the model without feedback and the closest model in which the yearly dependence is feedback errs in 47\% to 50\% of panels.

Other specifications give the same picture (Table~\ref{tab:specs} in \ref{app:tables}).
They add year effects, the fixed attributes of adjacent zones or zone fixed effects \citep{lee2010estimation}, take logarithms of the outcome, or replace contiguity by graphs based on distance or approximate truck travel time.
In none of the 21 cases do the log likelihoods of the SDM and the SDEM differ by as much as one unit, the absence of feedback is never rejected at the 5\% level once $\lambda$ is free, and the smallest average error of a test never falls below 40\%.
Contiguity describes the outcomes better than the other two graphs in Houston and Dallas--Fort Worth, by at least 10 units of log likelihood.

\subsection{Separate graphs for feedback and shocks}
\label{sec:twographs}

Feedback through shared carriers and backhauls should follow truck travel times, and shocks from land releases or zoning should follow shared borders.
The reverse is also conceivable, since a landlord can recruit tenants for the next parcel and labor markets extend along roads.
Table~\ref{tab:twographs} therefore estimates \eqref{eq:two} both ways with the covariates of the published specification, so that only the roles of the graphs change.

\begin{table}[!htbp]
\centering
\footnotesize
\caption{Separate graphs for feedback and shocks}
\label{tab:twographs}
\setlength{\tabcolsep}{3pt}
\begin{tabular*}{\linewidth}{@{\extracolsep{\fill}}llcccccccccc@{}}
\toprule
 & & \multicolumn{3}{c}{Borders carry feedback} & \multicolumn{3}{c}{Borders carry shocks} & & & \multicolumn{2}{c}{Shocks on both} \\
\cmidrule(lr){3-5}\cmidrule(lr){6-8}\cmidrule(l){11-12}
Area & Second & Borders & Second & & Borders & Second & & & Error & & \\[-1pt]
 & graph & $\rho$ & $\lambda$ & $p$ & $\lambda$ & $\rho$ & $p$ & $\Delta\ell$ & (\%) & $\rho$ & $p$ \\
\midrule
Houston & Distance & 0.098 & $-0.012$ & 0.253 & 0.099 & $-0.015$ & 0.822 & 0.22 & 43.9 & 0.084 & 0.45 \\
 & Travel time & 0.079 & 0.057 & 0.355 & 0.083 & 0.043 & 0.523 & 0.40 & 44.5 & 0.062 & 0.54 \\
\midrule
Austin & Distance & $-0.001$ & $-0.049$ & 0.996 & $-0.007$ & $-0.036$ & 0.711 & 0.07 & 46.7 & 0.014 & 0.89 \\
 & Travel time & $-0.004$ & $-0.047$ & 0.971 & $-0.012$ & $-0.023$ & 0.820 & 0.10 & 46.9 & 0.012 & 0.91 \\
\midrule
DFW & Distance & 0.150 & $-0.017$ & 0.035 & 0.146 & 0.010 & 0.881 & $-0.18$ & 39.6 & 0.071 & 0.44 \\
 & Travel time & 0.154 & $-0.040$ & 0.024 & 0.153 & $-0.020$ & 0.763 & $-0.02$ & 38.6 & 0.073 & 0.44 \\
\bottomrule
\end{tabular*}
\par\medskip
\begin{minipage}{\linewidth}\footnotesize
The second graph is distance decay or approximate travel time. In the first group feedback follows shared borders and shocks follow the second graph, and in the second group the roles of the graphs are reversed. The $p$-values refer to $\rho=0$ and come from the zone-level bootstrap with 9,999 draws. $\Delta\ell$ is the log likelihood of the first structure minus that of the second. Error is the smallest average error of a test between the first structure, at its estimates, and the closest structure with the roles reversed (Theorem~\ref{thm:twographs}). In the last two columns feedback follows shared borders and shocks may follow both graphs.
\end{minipage}
\end{table}

For Dallas--Fort Worth with travel time as the second graph, the two assignments give opposite answers.
If feedback follows borders and shocks follow travel times, the estimate of feedback is 0.154, with a $p$-value of 0.024 and a 95\% confidence set of $[0.04,\,0.28]$.
If the roles are reversed, the estimate is $-0.020$, with a $p$-value of 0.763 and a set of $[-0.20,\,0.20]$.
The log likelihoods differ by only 0.02, and distance decay gives the same contrast.
An analyst who tried only the first assignment would report that warehouses attract each other, and one who tried only the second would report that they do not.

Read by graph, the two assignments agree in all six rows of the table, including Houston and Austin, where neither yields clear evidence of feedback.
When the graphs exchange roles, the coefficient of shared borders changes by less than 0.01 and that of the second graph by less than 0.03.
Each coefficient stays with its graph, as Theorem~\ref{thm:twographs} says, and the smallest error of a test between the two assignments lies between 39\% and 47\%.
The small $p$-value of the first analyst therefore shows only that dependence follows shared borders.
In the simulations of Section~\ref{sec:misassigned}, the same test rejects as often without feedback as with it.
If this analyst let shocks follow both graphs, the estimate would fall to 0.073, with a $p$-value of 0.44 and a set of $[-0.32,\,0.44]$.
Adding the sectors of zones close by distance or travel time changes none of this.

If warehouses in Dallas--Fort Worth attracted each other through shared drayage or backhauls, one would expect that dependence follows travel times.
Instead, it links zones that touch, which is where a single industrial park or land release would leave its mark.
This is an interpretation and not a test, because the travel times are approximate and ignore the routes that carriers use, and because the graphs built from distance and travel time are much denser, with 23 to 57 neighbors per zone on average against about five for shared borders, so that the comparison is also one between a dense and a sparse graph.

\subsection{Persistence and zones without warehouses}
\label{sec:zeros}

Warehouse counts change slowly, and in dynamic models the count of the previous year has a coefficient of 0.86 to 0.88 (\ref{app:computation}).
These models raise the log likelihoods by 457 to 1,198 units on the same twelve years but leave the mechanism open.
The versions with feedback and with correlated shocks differ by at most 1.5 units, and neither is ahead in all three areas.
In both, little dependence arises within the year, with a spatial coefficient of at most 0.04, but effects can accumulate over the years.
For Dallas--Fort Worth the dynamic SDM implies a long-run feedback coefficient of 0.35, compared with 0.146 in the static SDM, and its 95\% set runs from $-0.12$ to values near one (\ref{app:computation}).
In the version with correlated shocks, a change at one site never reaches other zones.
The dynamic models therefore say even less about induced development than the static ones, and the rest of the paper keeps the static form of the published estimates.
With adjustment this slow, the static coefficient of 0.146 lies between the dependence within a year and the long-run value, and the multipliers that are computed from it should be read with this in mind.

Most counts are zero (Table~\ref{tab:panels}).
If firms respond only to warehouses that exist, a zone without any passes no feedback on to its neighbors.
The exchange is then no longer exact, and the two mechanisms lead to two spatial Tobit models \citep{qu2012lm,xu2015maximum},
\begin{equation*}
Y=\max\{0,\ \rho WY+g+U\}\qquad\text{and}\qquad Y=\max\{0,\ \tilde g+R_\lambda U\},
\end{equation*}
with the maximum taken entry by entry.
The first has exactly one solution for $|\rho|<1$.
The zeros add evidence, but not much.
At the SDM estimate of $\rho$, the most powerful test would err in 39\% of panels in Houston, 49\% in Austin and 34\% in Dallas--Fort Worth, compared with 42\%, 49\% and 38\% for a linear model with the same covariate function and variances.
An error of 5\% would still take about 16 panels of the size of Dallas--Fort Worth.
A score test of no feedback that allows for correlated shocks has $p$-values of 0.12, 0.87 and 0.12 if shocks are normal and 0.07, 0.88 and 0.05 if they are skewed, so what the zeros say depends on an assumption about the shocks.

\subsection{Sector associations under the two mechanisms}
\label{sec:sectors}

\begin{figure}[!htbp]
\centering
\includegraphics[width=\linewidth]{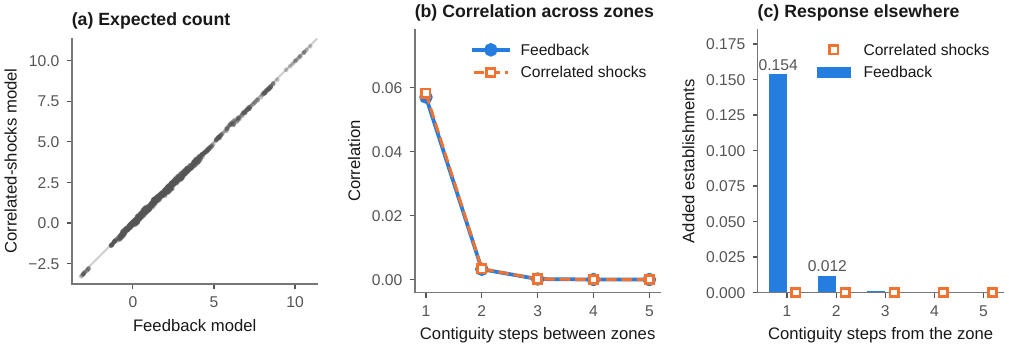}
\caption{Two models of the same data, Dallas--Fort Worth. The SDM (feedback) and the SDEM (correlated shocks) are fitted to the same panel with the same covariates. (a) Expected counts for 4,046 zone-years, with the 45-degree line. About 15\% are negative, because the published specification is linear in levels, and nearly all of these belong to zones without warehouses. (b) Correlation between zones of the deviations from the conditional mean, averaged over pairs at each distance. (c) Change in expected counts when one unit is added to the equation of one zone, summed over zones at each distance and averaged over the zone of origin.}
\label{fig:dfw}
\end{figure}

\begin{table}[!htbp]
\centering
\footnotesize
\caption{Associations of other sectors with warehousing under the two mechanisms}
\label{tab:sectors}
\setlength{\tabcolsep}{4pt}
\begin{tabular*}{\linewidth}{@{\extracolsep{\fill}}llrcrrcr@{}}
\toprule
 & & \multicolumn{3}{c}{Direct effect} & \multicolumn{3}{c}{Indirect effect} \\
\cmidrule(lr){3-5}\cmidrule(l){6-8}
Area & Sector & SDM & 95\% interval & SDEM & SDM & 95\% interval & SDEM \\
\midrule
Houston & E-commerce & 0.016 & $[-0.054,\,0.086]$ & 0.016 & $-0.061$ & $[-0.172,\,0.057]$ & $-0.059$ \\
 & Air transport & $-0.097$ & $[-0.218,\,0.021]$ & $-0.098$ & $-0.043$ & $[-0.219,\,0.154]$ & $-0.038$ \\
 & Water transport & $-0.103$ & $[-0.210,\,-0.002]$ & $-0.103$ & $-0.097$ & $[-0.357,\,0.160]$ & $-0.090$ \\
 & Truck transport & 0.031 & $[0.002,\,0.060]$ & 0.032 & 0.059 & $[0.002,\,0.117]$ & 0.055 \\
 & Manufacturing & 0.018 & $[0.003,\,0.031]$ & 0.018 & $-0.007$ & $[-0.033,\,0.019]$ & $-0.007$ \\
 & Wholesale & 0.021 & $[0.008,\,0.034]$ & 0.021 & 0.011 & $[-0.009,\,0.030]$ & 0.010 \\
 & Retail trade & $-0.006$ & $[-0.010,\,-0.001]$ & $-0.006$ & $-0.010$ & $[-0.021,\,0.000]$ & $-0.010$ \\
\midrule
Austin & E-commerce & 0.003 & $[-0.047,\,0.052]$ & 0.003 & $-0.036$ & $[-0.097,\,0.026]$ & $-0.036$ \\
 & Air transport & 0.124 & $[-0.029,\,0.283]$ & 0.124 & $-0.009$ & $[-0.232,\,0.205]$ & $-0.010$ \\
 & Water transport & $-0.044$ & $[-0.361,\,0.273]$ & $-0.044$ & 0.278 & $[-0.264,\,0.796]$ & 0.284 \\
 & Truck transport & 0.029 & $[-0.006,\,0.065]$ & 0.029 & 0.027 & $[-0.040,\,0.095]$ & 0.028 \\
 & Manufacturing & 0.028 & $[-0.002,\,0.059]$ & 0.028 & $-0.027$ & $[-0.089,\,0.033]$ & $-0.027$ \\
 & Wholesale & 0.022 & $[-0.002,\,0.047]$ & 0.022 & 0.008 & $[-0.022,\,0.037]$ & 0.008 \\
 & Retail trade & $-0.002$ & $[-0.008,\,0.003]$ & $-0.002$ & 0.004 & $[-0.003,\,0.011]$ & 0.004 \\
\midrule
DFW & E-commerce & 0.052 & $[-0.001,\,0.108]$ & 0.052 & 0.062 & $[-0.036,\,0.161]$ & 0.063 \\
 & Air transport & 0.001 & $[-0.059,\,0.062]$ & 0.001 & 0.005 & $[-0.186,\,0.194]$ & 0.005 \\
 & Water transport & 0.297 & $[-0.280,\,0.875]$ & 0.300 & $-0.016$ & $[-1.037,\,1.074]$ & 0.012 \\
 & Truck transport & 0.019 & $[-0.005,\,0.043]$ & 0.019 & 0.003 & $[-0.042,\,0.050]$ & 0.002 \\
 & Manufacturing & 0.006 & $[-0.012,\,0.025]$ & 0.006 & $-0.014$ & $[-0.043,\,0.014]$ & $-0.013$ \\
 & Wholesale & 0.018 & $[0.003,\,0.034]$ & 0.018 & 0.007 & $[-0.017,\,0.029]$ & 0.006 \\
 & Retail trade & $-0.002$ & $[-0.007,\,0.004]$ & $-0.001$ & $-0.010$ & $[-0.023,\,0.004]$ & $-0.009$ \\
\bottomrule
\end{tabular*}
\par\medskip
\begin{minipage}{\linewidth}\footnotesize
Change in the expected number of warehouses per additional establishment, averaged over zones. Direct effects refer to the same zone and indirect effects to all other zones together. Intervals are percentile intervals from a zone-level wild bootstrap of the SDM with 1,999 draws. Those of the SDEM are nearly identical.
\end{minipage}
\end{table}

A planner who asks how warehousing varies with other sectors does not need to know the mechanism.
Corollary~\ref{cor:responses} implies that the response to covariates is the same under both mechanisms, while the response to a change at one site is not.
Figure~\ref{fig:dfw} shows that the two models for Dallas--Fort Worth agree on the expected counts and on the correlation between zones, but that only the SDM predicts more warehouses in other zones after a change at one site.
The two fitted models satisfy the corollary only approximately, because each is restricted to the same linear terms, but the approximation is close.
Over the 21 pairs of sector and area in Table~\ref{tab:sectors}, the direct effects differ by at most 0.02 standard errors and the indirect effects by at most 0.14.
In Houston, ten more trucking establishments in a zone go with 0.31 more warehouses in that zone under the SDM and 0.32 under the SDEM, and with 0.59 and 0.55 more in the rest of the area.
The models disagree only about whether the second number passes through warehouses.

The confidence intervals come from the bootstrap and are wider than the published ones.
Of the 21 indirect effects, only that of trucking in Houston is distinguishable from zero.
Within zones, wholesale trade goes with more warehouses in Houston and Dallas--Fort Worth, manufacturing and trucking go with more in Houston, and retail trade and water transportation go with fewer in Houston.
The estimates are conditional associations, and the intervals are not adjusted for the number of comparisons.

\subsection{Graph networks and prediction in hidden zones}
\label{sec:validation}

Networks fit the panels better than the SDM, but they do not settle the mechanism either.
At the penalties chosen in a preliminary cross-validation, a GN-SDM of reach one raises the log likelihood of the SDM by 161 units in Houston, 36 in Austin and 20 in Dallas--Fort Worth.
In Houston part of the apparent feedback was due to curvature, and the coefficient falls from 0.094 to 0.062.
Over 15 pairs of models, however, the versions with feedback and with correlated shocks differ by at most 1.7 units (Table~\ref{tab:neuralfit} in \ref{app:tables}).
With both mechanisms in the model, the estimate of $\rho$ in Houston moves from 0.08 in the linear model to 0.11 and 0.15 in networks of reach one and two.

\begin{figure}[!htbp]
\centering
\includegraphics[width=\linewidth]{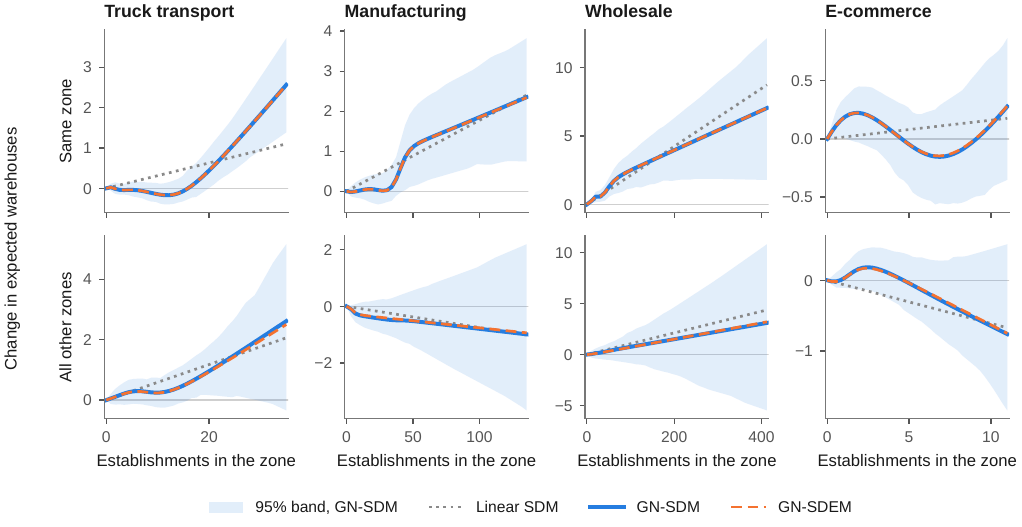}
\caption{Response of warehouse counts in Houston to the number of establishments of four sectors. Each curve gives the change in the expected number of warehouses when the number of establishments in one zone rises from zero to the value on the horizontal axis, in the same zone (top) and in all other zones together (bottom), averaged over zones. The shaded band holds 95\% of 200 bootstrap refits of the GN-SDM. The two networks have reach one and the same penalty.}
\label{fig:curves}
\end{figure}

The gain comes from the shape of the responses (Figure~\ref{fig:curves}).
In Houston, trucking establishments make no difference to warehousing in their zone until there are about 15 of them.
Beyond that number, each further one goes with about 0.13 more warehouses, four times the linear estimate, and in 2016 only 28 of the 240 zones had passed this point.
Manufacturing, the strongest predictor for Houston in the boosted trees of \citet{wang2023integrating}, shows a step between 35 and 50 plants.
The confidence bands exclude zero from about 20 trucking establishments and 44 plants onward.
Frequent service and backhauls may take a critical mass of carriers, and third-party storage a dense group of plants, but the panels contain no records of carrier agreements or storage contracts to test this.
The curves are almost the same under both mechanisms, since those of the GN-SDM and the GN-SDEM differ by at most 0.15 bootstrap standard errors over all seven sectors.
These thresholds are exploratory.
Only 28 of the 240 zones lie beyond the threshold for trucking, the bands hold the penalty fixed and start each refit at the full-sample solution, and by the log score the GN-SDM does not predict hidden zones better than the SDM in any area (Table~\ref{tab:nested}).

\begin{table}[!htbp]
\centering
\footnotesize
\caption{Prediction in hidden zones relative to the SDM}
\label{tab:nested}
\setlength{\tabcolsep}{4pt}
\begin{tabular*}{\linewidth}{@{\extracolsep{\fill}}lcccccc@{}}
\toprule
 & \multicolumn{3}{c}{Change in RMSE (\%)} & \multicolumn{3}{c}{Change in log score} \\
\cmidrule(lr){2-4}\cmidrule(l){5-7}
Filter & Houston & Austin & DFW & Houston & Austin & DFW \\
\midrule
\multicolumn{7}{@{}l}{\emph{Zone's own covariates, linear}} \\
None & $-2.8$ (1.8) & $-4.4$ (1.5) & 1.2 (1.1) & 14.6 (9.6) & 62.1 (21.0) & 12.7 (19.2) \\
Feedback & $-4.6$ (1.6) & $-4.3$ (1.5) & $-0.3$ (1.1) & 13.0 (5.1) & 48.9 (21.9) & 12.5 (10.7) \\
Shocks & $-4.0$ (1.5) & $-4.3$ (1.6) & $-0.5$ (1.1) & 9.9 (4.6) & 43.7 (22.2) & 15.1 (13.9) \\
\midrule
\multicolumn{7}{@{}l}{\emph{Own covariates and those of neighbors, linear}} \\
None & 0.7 (0.5) & 0.0 (0.4) & 2.1 (0.8) & 5.0 (5.8) & 15.9 (13.6) & $-3.6$ (5.7) \\
Feedback & 0 & 0 & 0 & 0 & 0 & 0 \\
Shocks & 0.1 (0.2) & 0.0 (0.1) & 0.5 (0.3) & $-0.2$ (0.5) & $-0.7$ (2.8) & $-0.1$ (0.8) \\
\midrule
\multicolumn{7}{@{}l}{\emph{Zone's own covariates, network}} \\
None & $-6.7$ (2.7) & $-0.3$ (1.8) & 0.8 (1.1) & 10.6 (12.9) & $-21.7$ (66.9) & 12.0 (18.5) \\
Feedback & $-8.2$ (2.8) & $-2.6$ (1.4) & $-0.8$ (1.0) & 8.2 (14.5) & $-16.8$ (68.1) & 12.2 (10.4) \\
Shocks & $-7.3$ (2.7) & 0.0 (2.0) & $-0.3$ (1.3) & 5.1 (12.4) & $-47.2$ (68.3) & 11.1 (15.1) \\
\midrule
\multicolumn{7}{@{}l}{\emph{Own covariates and those of neighbors, network}} \\
None & $-2.3$ (1.9) & 3.4 (2.4) & 2.2 (1.0) & $-3.9$ (12.9) & $-56.7$ (56.6) & $-11.0$ (7.0) \\
Feedback & $-2.8$ (2.0) & 4.9 (3.7) & $-0.2$ (0.6) & $-8.7$ (13.3) & $-96.5$ (55.6) & $-6.2$ (7.7) \\
Shocks & $-2.3$ (1.7) & 4.7 (3.3) & 0.6 (0.7) & $-8.9$ (13.4) & $-86.9$ (52.4) & $-7.1$ (7.4) \\
\bottomrule
\end{tabular*}
\par\medskip
\begin{minipage}{\linewidth}\footnotesize
The first group gives the change in root mean squared error relative to the SDM, with standard errors over zones. Lower is better. The second group gives the change in the joint log predictive density per 1,000 hidden zone-years, with standard errors over folds. Higher is better. Entries are averages over three random partitions of the zones into four folds. With covariates of neighbors, the linear models with a feedback or an error filter are the SDM and the SDEM, and the networks are the GN-SDM and the GN-SDEM.
\end{minipage}
\end{table}

Table~\ref{tab:nested} hides a quarter of the zones at a time and compares models with feedback, with correlated shocks and with neither.
As Section~\ref{sec:evidence} predicts, the choice between feedback and correlated shocks makes little difference.
The errors of the SDM and the SDEM differ by at most 0.5\%, and those of the GN-SDM and the GN-SDEM by at most 0.8\%.
The largest gap, 2.2 standard errors in favor of the GN-SDM in Dallas--Fort Worth, has no counterpart in the log score.
In Houston, networks lower the error by 2\% to 4\% relative to linear functions of the same covariates.
They change little in Dallas--Fort Worth and raise the error in Austin, which has only 94 zones.
Networks in which covariates interact (\ref{app:computation}) predict about as well as the SDM with one message-passing layer, and with two their error is 2.3\% to 4.6\% higher.
In these panels, a longer reach would weaken the evidence about feedback (Proposition~\ref{prop:depth}) without improving prediction.

Covariates of neighbors improve prediction in no area, so an analyst might drop them and compare a spatial lag model with a spatial error model.
An optimal test would then err in only 26\% of panels in Houston and 25\% in Dallas--Fort Worth (Table~\ref{tab:evidence}).
The data still do not decide, since the log likelihoods of the two models differ by at most 2.4 units, and with both mechanisms in the model no area has a $p$-value for no feedback below 0.17.
\section{Discussion and conclusions}
\label{sec:discussion}

\subsection{Key findings}
\label{sec:conclusions}

Logistics clusters can form because firms respond to each other or because they respond to the same local advantages.
This paper asked whether location data can distinguish the two mechanisms in a spatial Durbin model or a graph neural network.
On a single graph, fit cannot decide, because exchanging the two coefficients and adjusting the covariate function gives a second model that describes any data equally well (Theorem~\ref{thm:exchange}).
What separates the mechanisms is a restriction on how far covariates act, and the evidence behind it can be computed from one panel and shrinks with every step over which a network passes covariates (Theorem~\ref{thm:evidence}, Proposition~\ref{prop:depth}).
Persistent and yearly shocks with different spatial coefficients identify feedback without such a restriction, but only feedback that acts within the year, and this takes many zones (Proposition~\ref{prop:shocks}).
Separate graphs move the question to the assignment of the graphs, because each coefficient stays with its graph when the mechanisms are exchanged, and with weak dependence the two assignments are nearly equivalent (Theorem~\ref{thm:twographs}).

In three Texas metropolitan areas the evidence is slight.
If the fitted static SDM were the truth, even the most powerful test would confuse the two mechanisms in 40\% to 49\% of panels, and once shared advantages are admitted, none of the areas shows clear evidence of feedback.
Houston and Austin show little dependence of either kind, so that this conclusion rests mainly on Dallas--Fort Worth.
There, dependence follows shared borders more closely than approximate travel times, and feedback appears or disappears with the role that the analyst assigns to the borders.
All three areas lie in a range of weak dependence, and with stronger dependence the mechanisms can be separated (Section~\ref{sec:networksim}, Figure~\ref{fig:power}), so the conclusion concerns weak dependence without a credible exclusion restriction and not location data in general.
As in earlier work, the SDM and the SDEM imply similar spillovers of covariates \citep{burridge2016group}, and the SDM reports feedback when neighbors only share unobserved factors \citep{cook2020model}.
The estimates of the published study \citep{wang2025examining} are reproduced, and its lag coefficient measures how strongly adjacent zones develop together under either mechanism.

\subsection{Implications for planning and appraisal}
\label{sec:appraisal}

For a freight agency that forecasts from observed activity, the mechanism matters little.
Freight generation models take the establishments of a zone as inputs \citep{holguinveras2017using}, and the associations between warehousing and other sectors, including the thresholds that the networks suggest, are nearly the same under both mechanisms.
Such forecasts take the other sectors as given, and they do not imply that bringing wholesalers or carriers to a zone would bring warehouses.
The first three rows of Table~\ref{tab:decision} can therefore be reported without a view on the mechanism.
Across all assignments of graphs in Table~\ref{tab:twographs}, the effects of the seven sectors stay within 0.16 standard errors of the SDM values.

\begin{table}[!htbp]
\centering
\footnotesize
\caption{What the panel for Dallas--Fort Worth supports}
\label{tab:decision}
\setlength{\tabcolsep}{4pt}
\begin{tabular*}{\linewidth}{@{\extracolsep{\fill}}lccccc@{}}
\toprule
 & \multicolumn{3}{c}{Shared borders only} & \multicolumn{2}{c}{Borders and travel time} \\
\cmidrule(lr){2-4}\cmidrule(l){5-6}
 & & Both & 95\% & Borders carry & Borders carry \\
Quantity & SDM & mechanisms & set & feedback & shocks \\
\midrule
Direct effect, wholesale trade & 0.018 & 0.018 & $[0.003,\,0.034]$ & 0.018 & 0.018 \\
Indirect effect, e-commerce & 0.062 & 0.063 & $[-0.036,\,0.161]$ & 0.062 & 0.062 \\
Dependence along borders & 0.146 & 0.153 & $[0.04,\,0.26]$ & 0.154 & 0.153 \\
\midrule
Feedback $\rho$ & 0.146 & 0.068 & $[-0.32,\,0.38]$ & 0.154 & $-0.020$ \\
Outside multiplier $\tau$ & 0.166 & 0.073 & $[-0.26,\,0.58]$ & 0.177 & $-0.019$ \\
Break-even ratio $1-\rho$ & 0.85 & 0.93 & $[0.62,\,1.32]$ & 0.85 & 1.02 \\
\bottomrule
\end{tabular*}
\par\medskip
\begin{minipage}{\linewidth}\footnotesize
Effects are changes in the expected number of warehouses per additional establishment, with bootstrap intervals from the SDM. The third row is the sum of all coefficients on the contiguity graph. The other sets invert zone-level bootstrap tests in the model with both mechanisms, and those of the last two rows are images of the set for $\rho$. In the last two columns the other mechanism follows approximate travel time.
\end{minipage}
\end{table}

Zoning and tax policy, with which local agencies shape logistics development \citep{wang2023integrating}, are applied site by site, and here the mechanism matters.
Suppose that a tax abatement near Dallas would return \$0.90 in direct benefits per dollar of cost.
Under the SDM, \eqref{eq:bc} puts the average benefit to the region at \$1.05 per dollar, and the project passes.
Under the closest model with correlated shocks the benefit remains \$0.90, and the project fails. These amounts only illustrate what the static models imply, because the panels record no subsidy whose effect could be measured, and the dynamic models of Section~\ref{sec:zeros} leave an even wider range.
The same reversal occurs for every ratio of direct benefits to costs between 0.85 and one.
If the two models receive equal weight and either wrong decision is equally costly, a funding rule based on the panel errs in at least 40.5\% of cases at the fitted values.
By Corollary~\ref{cor:precision}, every estimator of the outside multiplier has an expected absolute error of at least 0.067 under one of the two models, which is two fifths of the multiplier that the SDM reports.
In the last three rows of the table, the break-even ratio of direct benefits to costs is 0.85 if borders carry feedback and 1.02 if they carry shocks, and the confidence set on a common graph runs from 0.62 to 1.32, so projects with ratios in this range cannot be decided from these data.
Two considerations narrow this range.
If unrecorded advantages are positively correlated between neighbors and feedback is not negative, feedback lies between zero and the sum $\rho+\lambda$, whose set ends at 0.26, so that the break-even ratio lies between 0.74 and one and the multiplier of the SDM is an upper bound.
The cost of a wrong decision is also limited: in the example above, a rule that funds projects with a ratio above 0.92 loses at most 8\% of the cost of a project under either model, compared with 15\% to 17\% for a rule that relies on the wrong one, and it is the minimax-regret rule in the sense of \citet{manski2004statistical}.

The mechanisms also call for different designs.
An agency that takes the multiplier at face value would size roads, utilities and industrial land around a subsidized site for 17 additional warehouses per 100.
If firms respond to shared advantages, that capacity would stand idle, while other zones with the same advantages would continue to grow.
As long as the mechanism is unknown, a cautious plan sizes the first phase for demand at the site and makes later phases conditional on observed entry nearby.

\subsection{Implications for modeling practice}
\label{sec:reporting}

Applied work is commonly advised to start from the SDM \citep{lesage2009introduction,elhorst2010applied}, and the results suggest what to add when feedback is of interest.
A study should state which change a spillover refers to.
For a change in an observed covariate, the SDM and the SDEM should give similar answers, and comparing the two is a useful check.
For a change in the return at one site, feedback should be estimated with shocks allowed on the same graph, with confidence sets for $\rho$ and for $\rho+\lambda$ from a zone-level bootstrap, because establishment counts are persistent.
The smallest error of a test between the two mechanisms, which takes one more regression after the SDM, shows how much the panel can decide (Theorem~\ref{thm:evidence}).
Separate coefficients for persistent and yearly shocks \citep{lee2012spatial} add a check that needs no restriction on the covariates (Proposition~\ref{prop:shocks}), although it detects only feedback within the year and should be read next to a dynamic specification when counts adjust slowly.
If feedback and shocks are given different graphs, the graphs should be exchanged and both fits reported, since evidence that dependence follows one graph is not evidence about the mechanism.

In a graph network, the reach is an identifying assumption, to be chosen from knowledge of how far covariates act and stated with the estimate, whereas the width can be chosen by validation.
A longer reach may predict better and at the same time remove the evidence about feedback, much as an unconstrained network predicts choices best but recovers willingness to pay less accurately than a linear model \citep{kim2024new}.

\subsection{Limitations}
\label{sec:limits}

The analysis has several limitations.
First, the travel times are built from distances and highway access and ignore the routes that carriers use.
Second, the Gaussian model for levels assigns probability to negative and fractional counts.
The exchange does not need normal shocks and extends to counts that are thresholds of a latent outcome, but not to firms that respond only to warehouses that exist or to feedback through the intensity of a count process \citep{lambert2010two}.
Such models separate the mechanisms through functional form, and their evidence is as good as the assumed distribution of the shocks.
Third, the counts of other sectors may themselves respond to warehouses.
The published study takes them as exogenous, and so do the associations reported here, whereas the exchange holds for every realization of the covariates and the shocks.
If they respond, the outside multiplier leaves out the development that comes through these sectors, and the exclusion of distant sectors, on which the evidence in Table~\ref{tab:evidence} rests, is harder to defend.
Fourth, the panels are small, include mini-storage and end in 2016, before much of the growth in fulfillment centers.
They contain no observations of truck trips, and several fixed attributes were measured near the end of the period or later.
The estimates illustrate a class of models and should not be read as a description of the industry today.
Fifth, the models are static, and none of the tests used here separates feedback that builds up over several years from lasting advantages that neighboring zones share (Sections~\ref{sec:reach} and~\ref{sec:zeros}).
Sixth, the results concern dependence between ZIP Code Tabulation Areas.
Benefits of locating next to other warehouses within a zone are netted against congestion in $\psi$, and with a row-normalized graph firms respond to the average and not to the total number of warehouses nearby, so the lack of clear evidence of feedback across zone borders says nothing about feedback within them.

\subsection{Directions for future research}
\label{sec:program}

The results point to data that could separate the two mechanisms.
Measured truck routes, records of shared carriers or the dates of land releases would describe the two graphs better, and they would identify feedback if they showed that shocks do not travel along the feedback graph (Section~\ref{sec:graphs}).
Panels for more metropolitan areas would add evidence, in particular for the test based on persistent and yearly shocks, which gains little from additional years.
The most direct evidence would come from changes that are known to act in their own zone only, because neighboring zones respond to such a change under feedback but not under correlated shocks alone.
A tax abatement with a sharp geographic limit could qualify, if eligibility in one zone does not alter costs or access in the next, whereas an improved interchange could not, because it changes neighboring zones directly.
Suppose that a program raises the equations of $n_1$ randomly chosen zones by $\delta$ warehouses from the middle of the panel onward, and that the model contains year effects and an indicator of the program, but not its average over neighbors.
The divergence in Theorem~\ref{thm:evidence} then grows with the square of $\delta$.
In Dallas--Fort Worth, with feedback of 0.146, an average error of 5\% requires $\delta=4.2$ in 30 zones, 3.2 in 60 zones or 2.6 in 120 zones.
The average zone there has 1.3 warehouses, so the program would have to be large unless feedback is stronger.
Agencies that phase a program over selected zones and record which zones were eligible and when could produce the evidence that the panels lack, and \citet{gibbons2012mostly} advocate such designs for spatial research in general.
Comparisons of sites that won a large facility with the runners-up, as in \citet{greenstone2010identifying}, are a design of this kind that needs no new program.
Pooling is another route, since the counts used here are published for every metropolitan area, and several dozen panels like that of Dallas--Fort Worth would bring the error to 5\% if their parameters were similar (Section~\ref{sec:texasinfo}).

A spatial lag alone does not show how much development a logistics park brings to its surroundings.
To identify such spillovers, one needs variation in the profitability of single sites that is plausibly exogenous and does not affect neighboring zones directly.

% Statements that belong in the anonymous manuscript.
% Everything that identifies the author is in titlepage.tex.
% Blue text marked with \confirm must be checked and completed before submission.

\section*{Data availability}

The establishment counts come from the ZIP Code Business Patterns of the US Census Bureau and are public.
The processed panels and contiguity matrices are those of \citet{wang2025examining} and will be made available on request.
The code will also be made available on request.

\section*{Declaration of generative AI and AI-assisted technologies in the manuscript preparation process}

During the preparation of this work, the author used Claude (Anthropic) and ChatGPT (OpenAI) to assist with language editing, code refinement, and checking intermediate algebraic steps. All theoretical derivations, empirical results, and cited sources were independently verified by the author. After using these tools, the author reviewed and edited the content as needed and takes full responsibility for the content of the published article.

\appendix
\section{Proofs}
\label{app:proofs}

\paragraph{Theorem~\ref{thm:exchange}(b)}
Fix a year, and let the diagonal matrix $\Sigma$ contain the variances of the shocks in that year.
With $P=A_\lambda A_\rho=I-(\rho+\lambda)W+\rho\lambda W^2$, the outcomes of that year have the covariance matrix $P^{-1}\Sigma P^{-\top}$.
Let $(\rho',\lambda',g')$ be another structure with the same conditional mean and covariance, and let $P'=A_{\lambda'}A_{\rho'}$ and $\Sigma'$ be its matrices.
For $Q=P'P^{-1}$, equality of the covariance matrices means that
\begin{equation*}
Q\Sigma Q^\top=\Sigma' .
\end{equation*}

\emph{Step 1: $Q$ is diagonal.}
Let $D$ be the diagonal matrix of the row sums of the adjacency matrix.
Then $DW$ is the adjacency matrix itself, which is symmetric, and $DW^k$ is symmetric for every $k$.
Since $Q$ is a function of $W$, the matrix $G=DQ$ is symmetric as well, so that $Q^\top D=DQ=G$.
The eigenvalues $\omega$ of $W$ are real and lie in $[-1,1]$.
The eigenvalues of $Q$ are therefore positive, because they equal
\begin{equation*}
\frac{(1-\rho'\omega)(1-\lambda'\omega)}{(1-\rho\omega)(1-\lambda\omega)} .
\end{equation*}
The symmetric matrix $D^{1/2}QD^{-1/2}$ has the same eigenvalues, so $G=D^{1/2}(D^{1/2}QD^{-1/2})D^{1/2}$ is positive definite.
Multiplying $Q\Sigma Q^\top=\Sigma'$ by $D$ from the left and from the right gives $G\Sigma G=D\Sigma'D$, and hence
\begin{equation*}
\bigl(\Sigma^{1/2}G\Sigma^{1/2}\bigr)^2=\Sigma^{1/2}D\Sigma'D\Sigma^{1/2} .
\end{equation*}
The right-hand side is diagonal with positive entries.
Such a matrix has only one positive definite square root, and that root is diagonal.
So $\Sigma^{1/2}G\Sigma^{1/2}$ is diagonal, and with it $G$ and $Q$.

\emph{Step 2: $Q$ is a multiple of the identity matrix.}
Since $Q$ is diagonal and commutes with $W$, its entries are equal for adjacent zones.
The graph is connected, so all entries are equal, and $P'=cP$ for some number $c$.

\emph{Step 3: The two coefficients are the same up to their order.}
Since the graph is connected and some pair of zones is more than one step apart, some pair is exactly two steps apart.
For that pair the entry of $W^2$ is positive, and those of $I$ and $W$ are zero.
Comparing this entry in $P'$ and $cP$ gives $\rho'\lambda'=c\,\rho\lambda$.
The terms in $W^2$ then cancel, and the diagonal entries give $c=1$, because $W$ has a zero diagonal.
What remains is $\rho'+\lambda'=\rho+\lambda$.
Two numbers are determined up to their order by their sum and their product.

\emph{Step 4: The covariate function is $g$ or $\tilde g$.}
Both structures have the conditional mean $m$, so $g'=A_{\rho'}m$.
This equals $A_\rho m=g$ if $\rho'=\rho$, and $A_\lambda m=\tilde g$ if $\rho'=\lambda$.
The structure is therefore $(\rho,\lambda,g)$ or $(\lambda,\rho,\tilde g)$. \qed

\paragraph{Corollary~\ref{cor:responses}}
By the proof of Theorem~\ref{thm:exchange}(a), both structures have the conditional mean $m=R_\rho g=R_\lambda\tilde g$ for every value of the covariates, so a change in the covariates has the same effect on expected counts under both.
A unit added to the equation of zone $j$ is multiplied by the inverse of the feedback filter, which is $R_\rho$ in the first structure and $R_\lambda$ in the second. \qed

\paragraph{Proposition~\ref{prop:local}}
By Theorem~\ref{thm:exchange}(b), the only structure that is equivalent to $(\rho,\lambda,g)$ is $(\lambda,\rho,\tilde g)$.
It has a different feedback coefficient unless $\rho=\lambda$, and it is admitted if and only if $\tilde g\in\mathcal G$, which gives \eqref{eq:exclude}.
(a) The set $\mathcal H_L$ is a linear space that contains $g$, so for $\rho\ne\lambda$ the function $\tilde g=g+(\rho-\lambda)q$ lies in it if and only if $q$ does.
(b) If $\mathcal G$ is a subset of $\mathcal H_L$ and $q\notin\mathcal H_L$, then $\tilde g\notin\mathcal H_L$ and hence $\tilde g\notin\mathcal G$.
The condition is not necessary, because $\tilde g$ may lie in $\mathcal H_L$ but outside $\mathcal G$. \qed

\paragraph{Proposition~\ref{prop:shocks}}
Write $P_\mu=A_{\lambda_\mu}A_\rho$ and $P_\varepsilon=A_{\lambda_\varepsilon}A_\rho$, so that $Y=m+P_\mu^{-1}\mu\one_T^\top+P_\varepsilon^{-1}\varepsilon$.
Let $\Gamma_\mu=P_\mu^{-1}\Sigma_\mu P_\mu^{-\top}$ and $\Gamma_\varepsilon=P_\varepsilon^{-1}\Sigma_\varepsilon P_\varepsilon^{-\top}$, where the diagonal matrices $\Sigma_\mu$ and $\Sigma_\varepsilon$ hold the variances of $\mu$ and $\varepsilon$.

\emph{Step 1: The data reveal $\Gamma_\mu$ and $\Gamma_\varepsilon$.}
Outcomes of the same year have the covariance matrix $\Gamma_\mu+\Gamma_\varepsilon$.
If yearly shocks are uncorrelated over years, outcomes of different years share only the persistent effects and have the covariance matrix $\Gamma_\mu$, so both matrices are known.
If yearly shocks are autoregressive with coefficient $\phi\in(-1,1)$, outcomes that are $h$ years apart have the covariance matrix $C_h=\Gamma_\mu+\phi^h\Gamma_\varepsilon$.
Then $C_0-C_1=(1-\phi)\,\Gamma_\varepsilon$ and $C_1-C_2=\phi\,(C_0-C_1)$.
The second equation gives $\phi$, the first gives $\Gamma_\varepsilon$, and $\Gamma_\mu=C_0-\Gamma_\varepsilon$.

\emph{Step 2: Each matrix reveals a pair of coefficients.}
By Steps 1 to 3 of the proof of Theorem~\ref{thm:exchange}(b), $\Gamma_\mu$ determines the pair $\{\rho,\lambda_\mu\}$ and $\Gamma_\varepsilon$ the pair $\{\rho,\lambda_\varepsilon\}$.

\emph{Step 3: The common coefficient is feedback.}
The two pairs are equal if and only if $\lambda_\mu=\lambda_\varepsilon$, so the data show whether the condition holds.
If it does, $\rho$ is the only coefficient that the pairs share.
Given $\rho$, the pairs determine $\lambda_\mu$ and $\lambda_\varepsilon$, and the conditional mean determines $g=A_\rho m$. \qed

\paragraph{Theorem~\ref{thm:evidence}}
Under both structures the random part of $Y$ is $R_\rho R_\lambda U$.
Multiplication by $A_\rho A_\lambda$ from the left and by $\Omega^{-1/2}$ from the right turns both distributions into normal distributions with identity covariance.
The means differ by
\begin{equation*}
A_\rho A_\lambda\{m-R_\lambda(g+(\rho-\lambda)v)\}\Omega^{-1/2}=A_\rho\{A_\lambda m-g-(\rho-\lambda)v\}\Omega^{-1/2}=(\rho-\lambda)A_\rho(q-v)\Omega^{-1/2}.
\end{equation*}
The divergence is half the squared length of this difference.
The most powerful test compares the likelihoods, and each of its error probabilities is the normal tail beyond half the distance $\sqrt{2K(v)}$.
Finally $A_\rho q=A_\rho WR_\rho g=Wg$. \qed

\paragraph{Prediction and counts}
By the chain rule, $K(v)$ is the divergence between the distributions of the observed part plus the expected divergence between the conditional distributions of the target.
Both terms are nonnegative, and the second is the expected difference in joint log predictive score.
Counts formed with the same thresholds are the same function of $Y$ under both structures, so equality in distribution carries over from $Y$.
A test based on the counts is also a test based on $Y$, so its average error is at least $p(v)$. \qed

\paragraph{Proposition~\ref{prop:depth}}
Let $v_d=\sum_{s=1}^{d}\rho^{s-1}W^{s}g$, which lies in $\mathcal D$ by assumption.
Since $q=WR_\rho g=\sum_{s\ge1}\rho^{s-1}W^{s}g$ and $A_\rho q=Wg$,
\begin{equation*}
q-v_d=\rho^dW^dq\qquad\text{and}\qquad A_\rho(q-v_d)=\rho^dW^dA_\rho q=\rho^dW^{d+1}g.
\end{equation*}
Theorem~\ref{thm:evidence} therefore gives
\begin{equation*}
K_*\le K(v_d)=\tfrac12(\rho-\lambda)^2\rho^{2d}\,\norm{W^{d+1}g}_\Omega^2 .
\end{equation*}
Each row of $W^{d+1}g\,\Omega^{-1/2}$ is a weighted average of rows of $g\,\Omega^{-1/2}$, so its squared length is at most $C_g^2$.
Summing over the $N$ zones gives \eqref{eq:depth}.
By \eqref{eq:kl}, an average error of at most $\alpha$ requires $K_*\ge2z_{1-\alpha}^2$, which yields the bound on $N$.
A message-passing network with a skip connection computes $v_d$ by the recursion $v_{d+1}=Wg+\rho Wv_d$ with $v_0=0$. \qed

\paragraph{Sharpness of the rate}
Let $T=1$, $\Omega=1$ and $\lambda=0$.
Let the covariates be independent across zones and $g=\sum_{r=0}^{\ell}W^r\varphi_r(x)$, where each $\varphi_r$ acts entry by entry and has mean zero and finite variance, and $\varphi_\ell(x)$ has the same positive variance $\nu$ in every zone.
Take $\mathcal G=\mathcal H_L$ with $L\ge\ell$, and let some pair of zones be more than $L$ steps apart.
A covariate function is chosen before the covariates are drawn, so the evidence is measured by $\min_v\E\{K(v)\}$ over $v$ in $\mathcal H_L$.
The best approximation of $q_i$ within reach $L$ is its conditional expectation given the covariates in that reach, and the remainder is $\sum_{d_{ij}>L}\sum_r(W^{r+1}R_\rho)_{ij}\varphi_r(x_j)$, where $d_{ij}$ is the number of steps between zones.
An entry $(W^k)_{ij}$ vanishes when $k<d_{ij}$.
The lowest power of $\rho$ in the remainder is therefore $\rho^{L-\ell}$.
It arises at distance $L+1$ from $r=\ell$, and the expected squared remainder is
\begin{equation*}
\rho^{2(L-\ell)}\,\nu\sum_{j:\,d_{ij}=L+1}\bigl[(W^{L+1})_{ij}\bigr]^2+O(|\rho|^{2(L-\ell)+1}).
\end{equation*}
Since the singular values of $A_\rho$ tend to one as $\rho\to0$, $\min_v\E\{K(v)\}$ is of exact order $\rho^2\rho^{2(L-\ell)}$.
This is the order in \eqref{eq:depth} with $d=L-\ell$ and $\lambda=0$.
The statement concerns the power of $\rho$ as $\rho\to0$, and at a fixed $\rho$ the smallest divergence can be far below the bound. \qed

\paragraph{Corollary~\ref{cor:precision}}
Let $f_1$ and $f_2$ be the densities of $Y$ under the two structures, so that $\int\min(f_1,f_2)=2p$.
For any estimate $a(Y)$, $|a-\tau(\rho)|+|a-\tau(\lambda)|\ge\Delta$.
Multiplying by $\min(f_1,f_2)$ and integrating shows that the two expected absolute errors add up to at least $2p\Delta$, so the larger one is at least $p\Delta$. \qed

\paragraph{Formulas for Propositions~\ref{prop:info} and~\ref{prop:kappa}}
Let $\sym M=(M+M^\top)/2$, let norms and inner products without a subscript be those of Frobenius, and let
\begin{equation}
\label{eq:matrices}
H=\sym(WR_\rho)-\frac{\tr(WR_\rho)}{N}I,\qquad B=\sym W,\qquad C=\sym(W^2)-\frac{\tr(W^2)}{N}I .
\end{equation}
The information from the covariance and the share $\kappa$ are
\begin{align}
I_C&=2T\norm{H}^2,\notag\\
\label{eq:proj}
I_{C\mid\lambda}&=2T\,\Bigl\lVert H-\frac{\ip{H}{B}}{\norm{B}^2}B\Bigr\rVert^2=2T\rho^2\,\Bigl\lVert C-\frac{\ip{C}{B}}{\norm{B}^2}B\Bigr\rVert^2+O(|\rho|^3),\\
\label{eq:kappa}
\kappa&=\frac{2T\ip{H}{B}}{I_\mu+2T\norm{H}^2}.
\end{align}

\paragraph{Proposition~\ref{prop:info}}
Let $\bar U=U\Omega^{-1/2}$, whose entries are independent standard normal.

\emph{Step 1: The score for $\rho$.}
Under the SDM, $WY=q+WR_\rho U$, and the score for $\rho$ is
\begin{equation*}
\ip{\bar U}{q\,\Omega^{-1/2}}+\bigl\{\tr(\bar U^\top WR_\rho\bar U)-T\tr(WR_\rho)\bigr\}.
\end{equation*}
The two terms are uncorrelated because the third moments of $\bar U$ vanish.

\emph{Step 2: The conditional mean.}
The scores for the covariate function have the form $\ip{\bar U}{b\,\Omega^{-1/2}}$, where $b$ is a combination of the regressors.
Projecting the first term on them leaves $\ip{\bar U}{(q-\Pi q)\Omega^{-1/2}}$, whose variance is $I_\mu$.

\emph{Step 3: The covariance.}
Only the symmetric part of $WR_\rho$ enters the second term, and removing the score for the scale of $\Omega$ subtracts the trace.
This leaves the centered quadratic form with matrix $H$, whose variance is $2T\norm{H}^2$.
The scores for the other directions of $\Omega$ act in the same way on all zones and are uncorrelated with it, because $H$ has zero trace.

\emph{Step 4: The shock coefficient.}
The score for $\lambda$ at $\lambda=0$ is the centered quadratic form with matrix $B$, since $W$ has zero trace.
Projecting it out gives the first expression in \eqref{eq:proj}.
As $\rho\to0$, $WR_\rho=W+\rho W^2+O(\rho^2)$, so $H=B+\rho C+O(\rho^2)$.
The part of $H$ orthogonal to $B$ is therefore $\rho$ times the part of $C$ orthogonal to $B$, up to $O(\rho^2)$, which gives the second expression.
At a general point the quadratic forms for $\rho$ and $\lambda$ have the matrices $WR_\rho$ and $WR_\lambda$.
They coincide when $\rho=\lambda$, and the covariance then carries no information about $\rho$ once $\lambda$ is estimated. \qed

\paragraph{Proposition~\ref{prop:kappa}}
Let $s$ be the score of the SDM and $\theta_*(\lambda)$ the parameter value that solves $\E_\lambda\{s(\theta)\}=0$.
The SDM is correct at $\lambda=0$, so differentiating this equation gives $\theta_*'(0)=J^{-1}\E(s\,s_\lambda)$, where $J$ is the information matrix of the SDM and $s_\lambda$ the score for $\lambda$.
The component for $\rho$ is the covariance between $s_\lambda$ and the score for $\rho$ after projection on the other scores, divided by $I_\rho$.
By the previous proof this covariance is $2T\ip{H}{B}$, which gives \eqref{eq:kappa}.
Without feedback $H=B$ and $\kappa=2T\norm{B}^2/I_\rho=I_C/I_\rho$.
The SDM likelihood depends on $Y$ through first and second moments only, so the same limit applies to nonnormal shocks with these moments. \qed

If the variances differ across zones, the limit in Proposition~\ref{prop:kappa} changes.
With the zone variances of the fitted residuals, it changes by at most 0.004 in the three Texas areas.

\paragraph{Theorem~\ref{thm:twographs}}
Write $A=I-\rho W$ and $\Lambda=I-\lambda V$.

\emph{Part (a).}
Since $g=m-\rho Wm$, the function $\check g$ equals $m-\lambda Vm=\Lambda m$.
The reversed structure has the feedback filter $\Lambda$ and the error filter $A$, so its mean is $\Lambda^{-1}\check g=m$.
Its random part is $\Lambda^{-1}A^{-1}U$, compared with $A^{-1}\Lambda^{-1}U$ in \eqref{eq:two}, and the two are equal if $W$ and $V$ commute.

\emph{Part (b), Step 1: The divergence.}
Let $Q=A\Lambda A^{-1}\Lambda^{-1}$, and let $m_2=m-\Lambda^{-1}\delta$ be the mean of the reversed structure with covariate function $\check g-\delta$.
The matrices $\Lambda A$ and $A\Lambda$ have the same determinant, so the log ratio of the densities of \eqref{eq:two} and of the reversed structure is
\begin{equation*}
\tfrac12\norm{A\Lambda(Y-m_2)}_\Omega^2-\tfrac12\norm{\Lambda A(Y-m)}_\Omega^2 .
\end{equation*}
Under \eqref{eq:two}, $\Lambda A(Y-m)=U$ and $A\Lambda(Y-m_2)=QU+A\delta$.
Since the rows of $U$ are independent $N(0,\Omega)$,
\begin{equation*}
\E\norm{U}_\Omega^2=NT\qquad\text{and}\qquad\E\norm{QU+A\delta}_\Omega^2=T\norm{Q}^2+\norm{A\delta}_\Omega^2 .
\end{equation*}
Half the difference of the two is \eqref{eq:kltwo} with $K_{WV}=\frac T2(\norm{Q}^2-N)$.

\emph{Part (b), Step 2: Small coefficients.}
Let $E=Q-I=(A\Lambda-\Lambda A)A^{-1}\Lambda^{-1}$.
Because $A\Lambda-\Lambda A=\rho\lambda(WV-VW)$, $E=\rho\lambda(WV-VW)$ up to terms of higher order.
The determinant of $Q$ is one, so $0=\log|I+E|=\tr E-\frac12\tr E^2+O(\norm{E}^3)$, and
\begin{equation*}
\norm{Q}^2-N=2\tr E+\norm{E}^2=\tr E^2+\norm{E}^2+O(\norm{E}^3)=2\norm{\sym E}^2+O(\norm{E}^3).
\end{equation*}
Therefore $K_{WV}=T\rho^2\lambda^2\,\norm{\sym(WV-VW)}^2$ up to terms of higher order. \qed

\paragraph{Reach on two graphs}
Let $\check g_d=g+(\rho W-\lambda V)\sum_{s=0}^{d-1}\rho^sW^sg$, which a network can produce when it passes its output up to $d$ more steps, the last of them along either graph.
Since $m-\sum_{s=0}^{d-1}\rho^sW^sg=\rho^dW^dm$, the reversed structure with this function has $\delta=\check g-\check g_d=\rho^d(\rho W-\lambda V)W^dm$.
Each multiplication by $W$ or $V$ averages rows, so the rows of $W^dm\,\Omega^{-1/2}$ have length at most $C_g/(1-|\rho|)$.
The first term in \eqref{eq:kltwo} is therefore at most
\begin{equation*}
\tfrac12\rho^{2d}\,\frac{(1+|\rho|)^2(|\rho|+|\lambda|)^2}{(1-|\rho|)^2}\,NC_g^2 ,
\end{equation*}
which falls with $d$ at the rate of Proposition~\ref{prop:depth}. \qed

\paragraph{Shocks on the feedback graph}
Let shocks follow $W$ with a small coefficient $\omega$ while the analyst fits \eqref{eq:two}, and let $B_W=\sym W$ and $B_V=\sym V$.
The argument for Proposition~\ref{prop:kappa} applies with two changes.
The score for the omitted coefficient $\omega$ at $\omega=0$ is the centered quadratic form with matrix $B_W$.
The score for $\rho$ is projected on the score for $\lambda$ as well, which is the centered quadratic form with matrix $B_V$ at $\lambda=0$.
Let $H_V$ be the part of $H$ orthogonal to $B_V$.
The estimate of $\rho$ then moves by $\kappa_V\omega$ to first order, with
\begin{equation*}
\kappa_V=\frac{2T\ip{H_V}{B_W}}{I_\mu+2T\norm{H_V}^2}.
\end{equation*}
Without feedback, $H=B_W$ and $\ip{H_V}{B_W}=\norm{H_V}^2$, so that
\begin{equation}
\label{eq:kappav}
\kappa_V=\frac{I_{C\mid\lambda}(W,V)}{I_\mu+I_{C\mid\lambda}(W,V)},\qquad
I_{C\mid\lambda}(W,V)=2T\,\norm{B_W}^2\Bigl(1-\frac{\ip{B_W}{B_V}^2}{\norm{B_W}^2\norm{B_V}^2}\Bigr).
\end{equation}
The information $I_{C\mid\lambda}(W,V)$ is positive unless $B_W$ and $B_V$ are proportional. \qed

\section{Estimation and computation}
\label{app:computation}

\paragraph{Counts that are not whole numbers}
The counts of manufacturing, wholesale and retail establishments in the panels were computed back from establishments per unit of land, with a land area that differs slightly from the original one.
In every zone they equal whole numbers times a single factor, which lies within 1\% of one in 98\% of zones.
With the whole numbers in their place, the estimates of $\rho$ in the SDM and of $\lambda$ in the SDEM stay the same to three decimals.

\paragraph{Likelihood}
With $\Omega=\sigma^2I_T+\sigma_\mu^2\one_T\one_T^\top$, the log likelihood of \eqref{eq:general} is
\begin{equation}
\label{eq:ll}
\ell=T\log|A_\rho|+T\log|A_\lambda|-\frac N2\log|\Omega|-\frac12\norm{A_\lambda(A_\rho Y-g)}_\Omega^2-\frac{NT}{2}\log(2\pi).
\end{equation}
For \eqref{eq:two}, $A_\lambda$ is replaced by $I-\lambda V$.
In the linear model the slopes and $\sigma^2$ are concentrated out, which leaves the spatial coefficients and one variance ratio.
The optimizer starts from several points because the likelihood can have a local maximum on each side of $\rho=\lambda$.

\paragraph{Additive networks}
Each $f_k$ and $\phi_{hk}$ is a sum of eight terms $a\tanh(bs+c)$, where $s$ is the standardized covariate, in the application after the transformation $\log(1+x)$.
The estimates maximize \eqref{eq:ll} minus the penalty $\{\zeta\norm{a}^2+0.1(\norm{b}^2+\norm{c}^2)\}/2$.
Linear coefficients are not penalized, so a large $\zeta$ returns the linear model.
Optimization uses L-BFGS-B with double-precision automatic differentiation and starts from the linear estimates.
In the application the best of three random starts is taken for each filter, and each filter is then restarted from the network found by the other, so that neither has an advantage from the starting point.
Networks that use only a zone's own covariates omit all terms with $h\ge1$.

\paragraph{Networks with interactions}
These networks add to the linear terms the output of 16 units $\tanh(x_iA+(Wx)_iB+c)$, where $x_i$ holds the seven sectors and thirteen fixed attributes of zone $i$.
With two layers, 16 further units take the first units and their averages over neighbors as input.
Each layer is a message-passing layer with mean aggregation and separate weights for a zone and its neighbors, as in \citet{hamilton2017inductive}.
Output weights carry the penalty $\zeta$, chosen among 300, 3,000, 30,000 and 300,000 by the nested validation described below.

\paragraph{Hidden zones}
Let $h$ be the set of hidden zones and $S$ the others.
Partition the columns of $P=A_\lambda A_\rho$ accordingly and set $E=P_SY_S-A_\lambda g$, $K_h=P_h^\top P_h$ and $M=I-P_hK_h^{-1}P_h^\top$.
Integrating the hidden rows out of \eqref{eq:ll} gives
\begin{equation*}
\ell_S=T\log|A_\rho|+T\log|A_\lambda|-\frac T2\log|K_h|-\frac{|S|}2\log|\Omega|-\frac12\norm{ME}_\Omega^2-\frac{|S|T}2\log(2\pi).
\end{equation*}
Given the observed zones, $Y_h$ is normal with mean $-K_h^{-1}P_h^\top E$ and covariance $\Omega\otimes K_h^{-1}$ for its stacked columns.
Both formulas hold for either filter and for both together. Hidden zones are scored by squared error and by this joint density \citep{gneiting2007strictly}.
Covariates of hidden zones are treated as known.

\paragraph{Nested validation}
Zones are divided at random into four folds.
For each outer fold and each penalty, networks are estimated with the outer fold and one other fold hidden, for two choices of the other fold, and scored on the latter only.
The penalty with the smallest total squared error, among 30, 300, 3,000 and the linear limit, is used to estimate the model with only the outer fold hidden.
No outcome of the outer fold influences the choice \citep{cawley2010over}.
The procedure is repeated for three random partitions.
Standard errors of the squared errors treat zones as independent after averaging over partitions, and those of the log scores are taken over folds.

\paragraph{Simulated panels}
The simulations of Sections~\ref{sec:coverage} and~\ref{sec:misassigned} keep the observed covariates and graphs.
Zone effects and yearly shocks have the variances of the fitted SDM, except where residuals are resampled.
At $\rho=\lambda$ the covariance scores of the two coefficients coincide.
Table~\ref{tab:equal} therefore reports a separate check with the Dallas--Fort Worth design and both coefficients at half the SDM estimate, for three laws of the shocks.
In the third law the yearly shocks of a zone follow $e_t=0.6\,e_{t-1}+0.8\,z_t$ with independent standard normal $z_t$, and the variances of its zone effect and shocks are multiplied by its number of neighbors relative to the average.
Coverage under the usual critical value then falls to 86\%, and the bootstrap restores it to 95\%.
In Section~\ref{sec:misassigned}, each of the 250 panels is tested by the four analysts at $\rho=0$ with 199 draws, and the same random numbers serve both truths.

\paragraph{Simulated networks}
In Section~\ref{sec:networksim} each process generates 100 panels with the 240 zones of Houston and ten years.
The covariates $x$ (trucking firms) and $v$ (wholesalers) are standard normal, vary smoothly over the graph through the filter $(I-0.6W)^{-1}$, and have 60\% of their variance fixed over time.
Zone effects and yearly shocks have unit variance.
With squares taken entry by entry, the covariate functions are
\begin{equation*}
g_1=1.5\tanh(x)+0.8\,W(x^2-1)+0.5v-0.3\,Wv\qquad\text{and}\qquad g_2=x+0.8(x^2-1)+0.5v .
\end{equation*}
Feedback and correlated shocks use $g_1$, and curvature only uses $g_2$.
Matched shocks use the function of reach two that is closest to the feedback process in the sense of Theorem~\ref{thm:evidence}, among polynomials of degree eight in each covariate.
The networks have the form \eqref{eq:net} without fixed attributes, with the penalty $\zeta=3$.

\paragraph{Dynamic models}
Both dynamic models contain the covariates of the SDM and the outcome of the previous year.
In the model with feedback, $\rho WY_t+\rho_1WY_{t-1}$ enters the equation of year $t$.
In the model with correlated shocks, $S_t=\lambda WS_t+\lambda_1WS_{t-1}+U_t$.
The two have the same number of parameters.
Both are estimated for years 3 to 14, conditional on the first two years, whose outcomes and spatial lags are added as regressors, and $U$ contains a random zone effect.
If $\phi$ is the coefficient of the zone's own previous outcome, a permanent change at one site reaches its neighbors in the long run with the coefficient $(\rho+\rho_1)/(1-\phi)$, which then takes the place of $\rho$ in \eqref{eq:tau}.
The bootstrap for its confidence set rebuilds the panel year by year.

\paragraph{Slow feedback}
The example in Section~\ref{sec:reach} takes $Y_t=\phi Y_{t-1}+\rho_1WY_{t-1}+\mu+\varepsilon_t$ on a torus of $17\times17$ zones with four neighbors each, $T=14$, no covariates, and zone effects and yearly shocks that are independent across zones.
The value $\phi=0.87$ lies in the range of the dynamic estimates, $\rho_1/(1-\phi)=0.35$ is the long-run coefficient of the dynamic SDM for Dallas--Fort Worth, and zone effects would account for half of the variance of the counts if $\rho_1$ were zero.
The static models of Section~\ref{sec:both} are evaluated at the parameter values that maximize their expected log likelihood under the stationary process.
The SDM and the SDEM return the same coefficient, 0.065, and the same expected likelihood. The model without feedback and with separate coefficients returns $\lambda_\mu=0.32$ and $\lambda_\varepsilon=0.04$. Adding feedback gives $\rho=-0.01$, leaves the other two coefficients almost unchanged and has an expected likelihood-ratio statistic below 0.01. Shares of the zone effects between 0.2 and 0.8 change these values by at most 0.03. With faster adjustment, $\phi=0.6$ at the same long-run coefficient, the added coefficient is 0.14, but its expected likelihood-ratio statistic is still only 0.04.
The example has a regular graph and no covariates, so it shows the direction of the effect and not its size in the Texas panels.

\paragraph{Zones without warehouses}
At $\rho=\lambda=0$ the two Tobit models of Section~\ref{sec:zeros} reduce to one Tobit model with random zone effects, which is estimated by maximum likelihood with the covariates of the SDM.
Let $\hat U=\E(U\mid Y)$ be its generalized residuals.
The scores for $\rho$ and $\lambda$ at this point are $\tr\{\hat U\Omega^{-1}(WY)^\top\}$ and $\tr\{\hat U\Omega^{-1}(W\hat U)^\top\}$ \citep{qu2012lm}.
The covariance matrix of all scores comes from 6,000 simulated panels.
Let $I_{\rho\mid\lambda}$ be the variance of the score for $\rho$ that is left after projection on the scores for $\lambda$, the slopes and the variances.
To second order in $\rho$ the smallest divergence between the two models is $\rho^2I_{\rho\mid\lambda}/2$, and \eqref{eq:kl} turns it into an average error.
In panels simulated from both models at the SDM estimate of $\rho$, a test based on the projected score has the same average error to within 1.3 percentage points.
The test in Section~\ref{sec:zeros} divides the projected score at the data by its zone-level standard error.
Its $p$-values come from 2,000 panels with correlated shocks and no feedback, with the Tobit model refitted to each.
The skewed shocks are centered exponential variables with the same variances.

\paragraph{Alternative graphs}
Let $d_{ij}$ be the great-circle distance in miles between the internal points of two zones and $e_i$ the distance from zone $i$ to the nearest highway.
Road distances are taken as $1.3$ times straight-line distances.
The first graph has weights proportional to $\exp(-d_{ij}/5)$ for $d_{ij}\le15$.
The second uses the travel time in minutes,
\begin{equation*}
t_{ij}=60\min\Bigl\{\frac{1.3\,d_{ij}}{30},\ \frac{1.3\,(e_i+e_j)}{30}+\frac{1.3\,d_{ij}}{60}\Bigr\},
\end{equation*}
which is the smaller of a trip on local streets at 30 miles per hour and a trip that reaches a highway, uses it at 60 miles per hour and leaves it.
Weights are proportional to $\exp(-t_{ij}/10)$ for $t_{ij}\le30$.
Every zone keeps at least its three nearest zones, the weight matrices are symmetric before rows are divided by their sums, and zones have 23 to 57 neighbors on average.
A measured network travel time would be preferable where it is available.

\paragraph{Separate graphs}
The likelihoods of \eqref{eq:two} and of the model with shocks on both graphs are maximized with analytic derivatives from several starting points.
The $p$-values in Table~\ref{tab:twographs} use 9,999 bootstrap draws and the confidence sets in Section~\ref{sec:twographs} 1,999 draws per tested value.
The divergence between a fitted structure and its reversal is \eqref{eq:kltwo}, with $\delta$ chosen by generalized least squares over the covariate functions of the published specification.
Because the two covariance matrices differ slightly, the average error $\Phi(-\sqrt{K/2})$ is an approximation.
Numerical integration of the exact error changes no entry of Table~\ref{tab:twographs} by more than 0.002 percentage points.

\paragraph{Bootstrap}
The bootstrap estimates the model under the tested value, recovers the matrix $U$, multiplies the row of each zone by an independent random sign and rebuilds the panel.
One sign per zone keeps the dependence over time within a zone and the differences in variance across zones.
If persistent and yearly shocks have separate coefficients, both residuals of a zone receive the same sign.
The procedure assumes that zones are independent after filtering and that the shocks of a zone are symmetric about zero.
If the shocks were known and not estimated, it would then be an exact randomization test.
With $B$ draws, a $p$-value is one plus the number of bootstrap statistics that reach the observed one, divided by $B+1$.
Confidence sets use 1,999 draws per tested value and a grid of width 0.02, so differences of a single step carry little weight.
The bands in Figure~\ref{fig:curves} refit the GN-SDM to 200 bootstrap panels, with the penalty held fixed.
Each refit starts at the full-sample solution and takes at most 500 iterations.

% ---------------------------------------------------------------------
% Elsevier asks that AI use in the research process be described in the
% methods, apart from the declaration before the references.
% Confirm that the statement is true, complete it, and remove \confirm.
% ---------------------------------------------------------------------
\paragraph{Use of AI tools}
Claude (Fable 5.2 and Opus 5.6, Anthropic) and ChatGPT (GPT-6.3 Astra, OpenAI) were used to assist in drafting and refining the analysis and plotting scripts. The author independently verified all code, reran the computations, and confirmed that every reported number, table, and figure matches the output.

\section{Two remarks on training criteria}
\label{app:training}

\paragraph{Squared error}
Networks are often trained by squared error.
If neighbors' outcomes are among the inputs, this distorts the feedback coefficient.
Take one cross section with $U$ of mean zero and covariance $\sigma^2I$, $\lambda=0$ and known $g$.
The value $a$ that minimizes $\E\norm{Y-aWY-g}^2$ satisfies
\begin{equation}
\label{eq:sse}
a-\rho=\frac{\sigma^2\tr(WR_\rho)}{\norm{q}^2+\sigma^2\norm{WR_\rho}^2}.
\end{equation}
Since $\tr W=0$, the trace equals $\rho\sum_i\omega_i^2/(1-\rho\omega_i)$ with the eigenvalues $\omega_i$ of $W$.
It has the sign of $\rho$, so squared error overstates the strength of feedback.
When the coefficients of $p$ regressors are estimated from the same data, the numerator becomes $\sigma^2\tr(M_DWR_\rho)$, where $M_D$ projects off the regressors.
It keeps its sign if $|\tr(WR_\rho)|$ exceeds the sum of the $p$ largest eigenvalues of $\sym(WR_\rho)$ in absolute value, and it can change sign on small graphs.
The likelihood in \eqref{eq:ll} avoids the problem through the terms $\log|A_\rho|$ and $\log|A_\lambda|$.

\paragraph{Neglected curvature}
Let $\Pi g$ be the best approximation of $g$ in a restricted class, $r=g-\Pi g$ the neglected part and $s^2=\sigma^2+\E\norm{r}^2/N$ the variance that the restricted model would assign.
At the true coefficient, with $H$ from \eqref{eq:matrices}, the expected score of the restricted model is
\begin{equation}
\label{eq:curve}
S(\rho)=s^{-2}\,\E\{r^\top Hr+r^\top WR_\rho\,\Pi g\}.
\end{equation}
The first term measures the spatial autocorrelation of the neglected part.
It is positive when covariates vary smoothly over space, which is how curvature creates apparent feedback in Table~\ref{tab:neuralmc}.
The second term is the covariance between the neglected part and the spillover of the part that is captured, and it can have either sign.

\section{Additional tables}
\label{app:tables}
\setcounter{table}{0}

Table~\ref{tab:specs} compares feedback and correlated shocks on a common graph under the specifications of Section~\ref{sec:alternatives}.
Table~\ref{tab:neuralfit} reports the linear and network models of Section~\ref{sec:validation} on the full panels.
Table~\ref{tab:equal} gives the coverage of confidence sets at equal coefficients (\ref{app:computation}).
Table~\ref{tab:neuralmc} gives the averages behind Figure~\ref{fig:networks} and the estimates of networks with both filters.

\begin{table}[!htbp]
\centering
\footnotesize
\caption{Feedback and correlated shocks under other specifications on a common graph}
\label{tab:specs}
\setlength{\tabcolsep}{4pt}
\begin{tabular*}{\linewidth}{@{\extracolsep{\fill}}llccccccc@{}}
\toprule
 & & SDM & SDEM & & \multicolumn{2}{c}{Both filters} & Error & \\
\cmidrule(lr){6-7}
Area & Specification & $\rho$ & $\lambda$ & $\Delta\ell$ & $\rho$ & $\lambda$ & (\%) & $p$ \\
\midrule
Houston & Published & 0.094 & 0.094 & 0.24 & 0.080 & 0.016 & 44.7 & 0.45 \\
 & Year effects & 0.072 & 0.072 & 0.09 & 0.049 & 0.025 & 45.9 & 0.57 \\
 & Neighbors' attributes & 0.088 & 0.083 & 0.82 & 0.133 & $-0.049$ & 44.0 & 0.20 \\
 & Zone fixed effects & 0.079 & 0.077 & 0.30 & 0.084 & $-0.006$ & 45.5 & 0.42 \\
 & Logarithmic outcome & 0.002 & $-0.004$ & $-0.01$ & 0.100 & $-0.105$ & 49.9 & 0.26 \\
 & Distance graph & 0.055 & 0.047 & 0.27 & 0.045 & 0.018 & 47.0 & 0.37 \\
 & Travel-time graph & 0.078 & 0.070 & 0.35 & 0.060 & 0.035 & 45.7 & 0.19 \\
\midrule
Austin & Published & $-0.018$ & $-0.020$ & $-0.01$ & 0.003 & $-0.022$ & 49.3 & 0.98 \\
 & Year effects & $-0.028$ & $-0.033$ & $-0.06$ & 0.015 & $-0.047$ & 48.9 & 0.90 \\
 & Neighbors' attributes & $-0.021$ & $-0.028$ & $-0.07$ & 0.030 & $-0.057$ & 49.3 & 0.82 \\
 & Zone fixed effects & $-0.006$ & $-0.007$ & 0.00 & 0.005 & $-0.012$ & 49.8 & 0.99 \\
 & Logarithmic outcome & $-0.012$ & $-0.017$ & $-0.03$ & 0.039 & $-0.055$ & 49.3 & 0.75 \\
 & Distance graph & $-0.053$ & $-0.066$ & $-0.15$ & $-0.025$ & $-0.051$ & 47.8 & 0.85 \\
 & Travel-time graph & $-0.046$ & $-0.066$ & $-0.19$ & $-0.013$ & $-0.058$ & 48.3 & 0.93 \\
\midrule
DFW & Published & 0.146 & 0.148 & $-0.21$ & 0.068 & 0.085 & 40.5 & 0.47 \\
 & Year effects & 0.133 & 0.135 & 0.04 & 0.071 & 0.069 & 41.3 & 0.38 \\
 & Neighbors' attributes & 0.140 & 0.143 & $-0.47$ & 0.056 & 0.092 & 42.0 & 0.56 \\
 & Zone fixed effects & 0.132 & 0.137 & $-0.95$ & 0.031 & 0.109 & 44.3 & 0.77 \\
 & Logarithmic outcome & 0.117 & 0.120 & $-0.23$ & 0.045 & 0.077 & 42.8 & 0.61 \\
 & Distance graph & 0.118 & 0.116 & 0.16 & 0.076 & 0.070 & 43.8 & 0.08 \\
 & Travel-time graph & 0.087 & 0.084 & 0.16 & 0.059 & 0.049 & 45.7 & 0.12 \\
\bottomrule
\end{tabular*}
\par\medskip
\begin{minipage}{\linewidth}\footnotesize
$\Delta\ell$ is the maximized log likelihood of the SDM minus that of the SDEM. Both filters is the model with feedback and correlated shocks on the same graph. Error is the smallest average error of a test between the SDM, at its estimates, and the closest model without feedback (Theorem~\ref{thm:evidence}), as in the SDM row of Table~\ref{tab:evidence}. The last column is the $p$-value for no feedback, $\rho=0$, in the model with both filters. In the rows for the distance and travel-time graphs, that graph replaces contiguity for both mechanisms.
\end{minipage}
\end{table}

\begin{table}[!htbp]
\centering
\footnotesize
\caption{Linear and network models under the two mechanisms, full panels}
\label{tab:neuralfit}
\setlength{\tabcolsep}{4pt}
\begin{tabular*}{\linewidth}{@{\extracolsep{\fill}}lclccccccc@{}}
\toprule
 & & & \multicolumn{3}{c}{One mechanism} & \multicolumn{3}{c}{Both filters} & Error \\
\cmidrule(lr){4-6}\cmidrule(lr){7-9}
Area & $L$ & Covariate function & $\rho$ & $\lambda$ & $\Delta\ell$ & $\rho$ & $\lambda$ & $\rho+\lambda$ & (\%) \\
\midrule
Houston & 1 & Linear & 0.094 & 0.094 & 0.24 & 0.080 & 0.016 & 0.095 & 44.7 \\
 & 1 & Network (30) & 0.062 & 0.058 & 0.48 & 0.109 & $-0.054$ & 0.055 & 38.4 \\
 & 1 & Network (100) & 0.067 & 0.062 & 0.32 & 0.133 & $-0.075$ & 0.058 &  \\
 & 2 & Linear & 0.083 & 0.080 & 0.48 & 0.104 & $-0.023$ & 0.082 & 46.7 \\
 & 2 & Network (30) & 0.046 & 0.032 & 0.55 & 0.151 & $-0.123$ & 0.028 & 41.6 \\
\midrule
Austin & 1 & Linear & $-0.018$ & $-0.020$ & $-0.01$ & 0.003 & $-0.022$ & $-0.020$ & 49.3 \\
 & 1 & Network (100) & $-0.046$ & $-0.056$ & 0.18 & 0.039 & $-0.096$ & $-0.057$ & 46.6 \\
 & 1 & Network (30) & $-0.057$ & $-0.059$ & 0.47 & $-0.050$ & $-0.009$ & $-0.058$ &  \\
 & 2 & Linear & $-0.042$ & $-0.037$ & 0.11 & $-0.059$ & 0.019 & $-0.041$ & 47.6 \\
 & 2 & Network (100) & $-0.086$ & $-0.096$ & 0.15 & $-0.002$ & $-0.094$ & $-0.096$ & 42.0 \\
\midrule
DFW & 1 & Linear & 0.146 & 0.148 & $-0.21$ & 0.068 & 0.085 & 0.153 & 40.5 \\
 & 1 & Network (3,000) & 0.142 & 0.144 & 0.66 & 0.086 & 0.063 & 0.149 & 39.6 \\
 & 1 & Network (100) & 0.123 & 0.123 & 0.51 & 0.089 & 0.038 & 0.127 &  \\
 & 2 & Linear & 0.147 & 0.146 & 0.58 & 0.098 & 0.055 & 0.153 & 41.7 \\
 & 2 & Network (3,000) & 0.143 & 0.141 & 1.69 & 0.119 & 0.027 & 0.146 & 41.0 \\
\bottomrule
\end{tabular*}
\par\medskip
\begin{minipage}{\linewidth}\footnotesize
$L$ is the reach, and penalties are in parentheses. The columns for one mechanism give $\rho$ from the model with feedback, $\lambda$ from the model with correlated shocks, and the log likelihood of the former minus that of the latter. Error is the average error of the most powerful test between the feedback model and the closest model without feedback that differs from it in the linear terms only. For the networks it is a lower bound on the smallest error within the class of networks, and since each row is evaluated at its own estimates, the errors are not comparable across rows. A linear function of reach one is the published specification, and one of reach two adds the sectors two steps away.
\end{minipage}
\end{table}

\begin{table}[!htbp]
\centering
\small
\caption{Coverage of 95\% confidence sets for feedback when both coefficients are equal (\%)}
\label{tab:equal}
\begin{tabular*}{\linewidth}{@{\extracolsep{\fill}}lccc@{}}
\toprule
 & \multicolumn{2}{c}{Coverage} & Median critical value \\
\cmidrule(lr){2-3}
Shocks & $\chi^2$ & Bootstrap & of the bootstrap \\
\midrule
Normal & 96.8 & 95.6 & 3.30 \\
Centered exponential & 94.8 & 96.4 & 3.31 \\
Unequal variances, serially correlated & 86.2 & 94.6 & 5.87 \\
\bottomrule
\end{tabular*}
\par\medskip
\begin{minipage}{\linewidth}\footnotesize
Based on 500 simulated panels per row with the design of Dallas--Fort Worth and $\rho=\lambda=0.073$, and 399 bootstrap draws per panel. The usual critical value is 3.84. The standard error of a coverage rate is at most 1.6 percentage points.
\end{minipage}
\end{table}

\begin{table}[!htbp]
\centering
\small
\caption{Feedback reported by linear and network models under four processes}
\label{tab:neuralmc}
\setlength{\tabcolsep}{3pt}
\begin{tabular*}{\linewidth}{@{\extracolsep{\fill}}lcccccccc@{}}
\toprule
 & & \multicolumn{3}{c}{Feedback filter only} & \multicolumn{2}{c}{Both filters} & \multicolumn{2}{c}{Feedback chosen (\%)} \\
\cmidrule(lr){3-5}\cmidrule(lr){6-7}\cmidrule(l){8-9}
Process & True $\rho$ & SDM & $L=1$ & $L=2$ & $\rho$ & $\lambda$ & $L=1$ & $L=2$ \\
\midrule
Feedback & 0.3 & 0.45 & 0.30 & 0.30 & 0.35 & $-0.07$ & 96 & 76 \\
 &  & (0.04) & (0.02) & (0.02) & (0.06) & (0.08) &  &  \\
Correlated shocks & 0.0 & 0.36 & 0.28 & 0.29 & 0.07 & 0.23 & 20 & 51 \\
 &  & (0.04) & (0.02) & (0.02) & (0.13) & (0.13) &  &  \\
Matched shocks & 0.0 & 0.45 & 0.30 & 0.30 & 0.34 & $-0.06$ & 96 & 74 \\
 &  & (0.04) & (0.02) & (0.02) & (0.06) & (0.08) &  &  \\
Curvature only & 0.0 & 0.12 & $-0.01$ & $-0.01$ & 0.01 & $-0.02$ & -- & -- \\
 &  & (0.04) & (0.03) & (0.03) & (0.09) & (0.09) &  &  \\
\bottomrule
\end{tabular*}
\par\medskip
\begin{minipage}{\linewidth}\footnotesize
Averages over 100 panels, with standard deviations in parentheses. $L$ is the reach of the network. The network with both filters has reach one. The last two columns give the percentage of panels in which the network with a feedback filter has a higher likelihood than the network of the same reach with an error filter. They do not apply where neither mechanism is present.
\end{minipage}
\end{table}

\clearpage

\bibliographystyle{elsarticle-harv}
\bibliography{references}

\end{document}